\documentclass[fleqn,usenatbib]{mnras}

\usepackage{newtxtext,newtxmath}
\usepackage{bm}
\usepackage{multirow}
\usepackage{soul}

\usepackage[T1]{fontenc}

\DeclareRobustCommand{\VAN}[3]{#2}
\let\VANthebibliography\thebibliography
\def\thebibliography{\DeclareRobustCommand{\VAN}[3]{##3}\VANthebibliography}

\usepackage{graphicx}	
\usepackage{amsmath}	
\usepackage{comment}
\graphicspath{{figures/}}

\newcommand{\mso}{$\mathcal{M}_{\odot}$}    
\newcommand{\ngc}{$N_\textrm{GC}$}  

\newcommand{\grad}{$^{\circ}$}
\newcommand{\meta}{$[\rm{Fe}/\rm{H}]$}  
\newcommand{\ha}{${\rm H}\alpha$}

\newcommand{\fwhm}{{\sc fwhm}}

\usepackage{siunitx}
\usepackage[switch]{lineno}
\usepackage{threeparttable}

\title[Ages and metallicities of NGC~4258 GCs]{Ages and metallicities of Globular Clusters in NGC~4258 using GTC/OSIRIS spectra}

\author[Lomel\'i-N\'u\~nez et al.]{Luis Lomel\'i-N\'u\~nez,$^{1}$\thanks{E-mail: luislomeli@ov.ufrj.br (LLN).}
Rosa A. González-Lópezlira,$^{2,3}$\thanks{E-mail: r.gonzalez@irya.unam.mx (R.A.G.L.). Corresponding author.}
B. Cuevas-Otahola,$^{4}$ J. A., Alzate-Trujillo,$^{5}$
\newauthor
Y. D. Mayya,$^{6}$
A. Cortesi,$^{1}$
V. M. A. Gómez-Gonz\'alez,$^{7}$
Vasiliki Fragkou,$^{1}$ Lino H. Rodr\'iguez-Merino$^{6}$
\newauthor
and P. A. Ovando$^{6}$
\\
$^{1}$Valongo Observatory, Federal University of Rio de Janeiro, Ladeira Pedro Antonio 43, Saude Rio de Janeiro, RJ, 20080-090, Brazil\\
$^{2}$Instituto de Radioastronomía y Astrofísica, UNAM, Campus Morelia, Michoacán, C.P. 58089, Mexico \\
$^{3}$Center for Astrophysics | Harvard \& Smithsonian, 60 Garden Street, Cambridge, MA 02138, USA \\
$^{4}$Instituto de Astronomía, Universidad Nacional Autónoma de México., A.P. 70-264, 04510. Ciudad de México, México \\
$^{5}$Centro de Estudios de Física del Cosmos de Arag\'on\\
$^{6}$Instituto Nacional de Astrof\'isica \'Optica y Electr\'onica, Luis Enrique Erro 1, Tonantzintla 72840, Puebla, Mexico\\
$^{7}$Institut für Physik und Astronomie, Universität Potsdam, Karl-Liebknecht-Str. 24/25, 14476 Potsdam, Germany }

\date{Accepted XXX. Received YYY; in original form ZZZ}

\pubyear{\the\year{}}

\begin{document}
\label{firstpage}
\pagerange{\pageref{firstpage}--\pageref{lastpage}}
\maketitle

\begin{abstract}
We present the results of an optical spectroscopic analysis of globular cluster (GC) candidates in the nearby spiral galaxy NGC~4258, located at a distance of  7.57~Mpc. The spectra were obtained in multi-object spectroscopy mode using the OSIRIS instrument on the 10.4~m Gran Telescopio Canarias (GTC), at a spectral resolution of $R \sim 1000$. 
Objects with continuum signal-to-noise ratio $>10$ were analyzed, and those with radial velocities in the range $300 \lesssim v_{\mathrm{obs}} \lesssim 750$~km~s$^{-1}$ were considered members of NGC~4258. 
We identify 24 objects as classical GCs, with ages $>10$~Gyr and metallicities $-2.1 < \mathrm{[Fe/H]} < -0.1$, while the remaining 10 are classified as intermediate-age clusters, with ages between 1 and 7.5~Gyr. The resulting age-metallicity distribution is consistent with those observed in GC systems of other spiral galaxies, such as the Milky Way and M31. 
We combine our measurements with age and metallicity data for GC systems in nearby spiral galaxies ($\lesssim 18$~Mpc), derived using similar methodologies, to investigate GC formation and evolution within a cosmological framework. We find that metal-poor GCs ([Fe/H] $< -1$) formed up to $\sim$6~Gyr after the onset of GC formation, whereas clusters younger than 8~Gyr are predominantly metal-rich. Our results support a scenario in which GC formation in spiral galaxies proceeds over extended timescales, with metal-poor clusters tracing early assembly processes and younger populations reflecting more recent, metal-enriched star formation.

\end{abstract}




\section{Introduction}

Globular clusters (GCs) are among the oldest components of their parent galaxies, dating back to their early stages of formation. Hence, GCs are tracers of the formation and assembly history of galaxies \citep[e.g.,][]{Ashman:1998, Brodie:2006, Forbes:2018}. Furthermore, their size (half-light radii of $\sim$5~pc) and high luminosities ($M_V = -5$ to $-10$ mag) make them easily detectable at large distances. The properties of GC systems, such as their total number and mass, are correlated with the mass build-up of their host galaxies and dark matter halos, and can therefore provide valuable tracers of galaxy assembly and interactions \citep[e.g.,][]{Forbes:2018, Choksi:2019}.

The availability of wide-field digital detectors on ground-based telescopes and the increased spatial resolution offered by the Hubble Space Telescope (HST) in the 1990s opened up the study of GC systems in external galaxies \citep{Harris:1991}. Nowadays, with the James Webb Space Telescope (JWST), it is possible to observe GCs at different redshifts \citep[e.g.,][]{Harris:2023, Diego:2023, Harris:2024}. Unlike GCs in the Milky Way (MW), which are selected on the basis of their morphological appearance, samples of GCs in external galaxies are defined through the photometric properties of compact sources in imaging data \citep[see e.g.,][]{Chandar5galaxias:2004, Mayra:2010, Lomeli:2017, Lomeli:2022}.

We can understand the assembly processes of GC systems by first identifying GC candidates using photometric methods, analyzing colour-magnitude and colour–colour diagrams. These techniques can be used to study their integrated properties, such as colours, and to identify GC subpopulations \citep{Lomeli:2022}. However, they can be biased by contaminating light from other sources and by the degeneracy between age and metallicity. 
In contrast, the spectroscopic classification of GCs is less affected by these biases \citep[e.g.,][]{Worthey:1994, Nantais:2010, Brito:2011, Lomeli:2024, Miguel:2025}, providing a more reliable characterization of the stellar population and its kinematics.
Nevertheless, spectroscopic surveys require large amounts of telescope time, which is prohibitive for covering large areas of the sky. Moreover, they suffer from a hard-to-model incompleteness due to mask construction. 

In the literature, there are photometric studies of large samples of GCs \citep[see e.g.,][]{Harris:1991, Whitmore:1995, Chandar5galaxias:2004, Mayra:2010, Fedotov:2011, Munoz:2014, Lomeli:2017, Lomeli:2022, Lomeli:2022b}, as well as spectroscopic studies of a limited number of GCs in elliptical and spiral galaxies \citep[see e.g.,][]{Brito:2011, Ko:2018, Wang:2021, Kim:2021, Escudero:2022, Ovando:2024, Miguel:2025}. 
A common result of photometric studies of GC systems is the bimodal distribution of colours
\citep{Zepf:1993, Gebhardt:1999, Larsen:2001}. 
A correlation between optical colour and metallicity is also observed in different galaxies \citep[e.g.,][]{Peng:2006, Brito:2011}. Given this correlation, the bimodal optical colour distribution has been attributed to a bimodality in metal abundance \citep[see e.g.,][]{Brodie:2006}.
The bimodality would indicate the presence of two distinct GC populations: metal-poor (commonly referred to as blue) and metal-rich (or red). These two GC populations also appear to be spatially segregated, with metal-poor blue GCs having a larger scale length than metal-rich red GCs \citep[e.g.,][]{Larsen:2003, Webb:2012, Kartha:2014}.

To explain the origin of the metallicity bimodality of GC systems, two interpretations are commonly proposed:
(a) {\it a major-merger scenario}, advanced by \citet{Ashman:1992}, in which the metal-poor GCs are accreted from the progenitor merging spiral galaxies, while the metal-rich GCs are formed {\it in situ}, in metal-enriched gas, following the merger event;
(b) {\it an accretion scenario}, which invokes the mass–metallicity relation and was presented by \citet{Cote:1998}, in which the metal-rich GCs are formed {\it in situ} within a massive seed galaxy, while the metal-poor GCs are formed in less massive satellite galaxies that are subsequently acquired by the host galaxy through accretion processes.

In the major-merger scenario, metal-poor and metal-rich GCs form before and after the merger event, respectively. As a result, metal-poor GCs are expected to be systematically older than their metal-rich counterparts. This model implies an age spread among the GC population; in particular, it predicts the presence of intermediate-age clusters (approximately 5–10~Gyr).
In contrast, the accretion scenario proposes that both metal-poor and metal-rich GCs existed in the progenitor galaxies prior to the accretion events.
In this case, the relative ages of the two GC subpopulations are determined by the formation epochs of progenitor galaxies of different masses and their associated dark matter haloes \citep[see][]{Peebles:1984, Rosenblatt:1988}.
Alternatively, due to the non-linear colour–metallicity relations observed in GC systems, colour bimodality may not necessarily reflect a true metallicity bimodality \citep[e.g.,][]{Yoon:2006, Blakeslee:2012}. In such cases, the observed bimodality in colour can result from a unimodal metallicity distribution, transformed by the non-linear dependence of colour on metallicity.

On the other hand, recent simulations have introduced other possible scenarios.
Results from the E-MOSAICS simulations \citep{Pfeffer:2023} suggest that, in massive galaxies ($M > 10^{10}$~\mso), bimodal GC metallicity distributions can arise from dynamical evolution and cluster disruption of initially unimodal populations, without invoking distinct formation mechanisms for metal-poor and metal-rich GCs.
\citet{Joschko:2024}, who also analysed the E-MOSAICS data, found that the peak of cluster formation occurs around redshift $z \simeq 2.5$, preceding the peak of cosmic star formation at $z \simeq 2$; this offset increases with decreasing galaxy mass.
On the observational side, \citet{Adamo:2024} report five candidate proto-star clusters in a galaxy at redshift $z \sim 10$ (when the Universe was approximately 400 million years old). These proto-clusters exhibit masses of $\sim 10^{6}$~\mso, compact radii of about 1~pc, and extremely high stellar densities ($\sim 10^{5}$~\mso~pc$^{-2}$). Such extreme properties suggest that they may represent the precursors of today’s GCs.

Most age determinations of extragalactic GCs are based on the analysis of colours and spectral energy distributions (SEDs), which facilitate the study of integrated properties.
However, photometrically based quantities suffer from age, reddening, and metallicity degeneracies, which make the derived results unreliable.
On the other hand, the availability in recent years of multi-object spectrographs (MOS) and/or integral field unit (IFU) facilities on large telescopes, covering reasonably large fields of view (FoV), has enabled age determinations that are largely free from these degeneracies.
Moreover, modern analysis techniques applied to the spectra of unresolved stellar populations allow the determination of ages and metallicities with sufficient precision to distinguish between the predictions of different cosmological scenarios of galaxy formation.
In this work, we use new spectroscopic data for the GC system of NGC~4258, a nearby giant spiral (Sbc) galaxy located at a distance of 7.576~Mpc \citep[$m-M = 29.397 \pm 0.082$~mag;][]{Reid:2019}, together with available data for other GC systems, to search for the presence of intermediate-age clusters and to explore the age–metallicity relation in GC systems.

Our group has conducted previous studies of the GC population in NGC~4258. The first detection of GCs was reported by \citet[][hereafter G17]{Lomeli:2017}, who identified a sample of 39~GC candidates. Subsequently, \citet[][hereafter G19]{Rosa:2019} spectroscopically confirmed 17 of 23 observed candidates; they also found, unexpectedly, that the GCs, which are mostly metal-poor, corotate with the H\textsc{i} disc, even at large galactocentric distances.
In this work, we continue the study of the GC system of NGC~4258. Our main goal is to determine the ages and metallicities of the GC candidates in NGC~4258 using spectroscopic data obtained with the OSIRIS instrument on the 10.4-m Gran Telescopio Canarias (GTC).
In \S2, we describe the sample of GC candidates, the spectroscopic data, and the reduction and extraction procedures.
In \S3, we explain the methods used to determine velocities, ages, and metallicities.
In \S4, we present a detailed analysis of the GC system of NGC~4258.
In \S5, we present our concluding remarks.

\begin{table*}
    \setlength\tabcolsep{10.5pt}
	\centering
    \begin{small}    
	\caption{Log of MOS spectroscopic observations with GTC/OSIRIS in NGC~4258.}
	\label{tab:example_table}
	\begin{tabular}{l c c c c c c c c c c} 
        \hline
Run              &  Date    & PA   & SW  & Exp. time & AM  &  Seeing & Night & Std  \\ 
(1)                    & (2)   &  (3)     & (4)  & (5) & (6)       & (7) &  (8)    &  (9)  \\ 

         \hline
2017A-NS1    & 2017-05-24 &  270  &  1.0 & 3$\times$1325 & 1.42 & 0.7 & Dark, clear & Ross 640 \\
2017A-EW4    & 2017-05-30 &   0   &  1.0 & 2$\times$1325 & 1.24 & 0.8 & Gray, clouds & GD153 \\
2017A-EW4    & 2017-05-31 &   0   &  1.0 & 1325 & 1.39 & 0.8 & Gray, clouds  &  GD153 \\
\hline
2018A-NS2b   & 2018-05-15  & 270 & 1.0 & 3$\times$1325 & 1.38 & 2.0-2.5 & Dark &  GD140 \\
2018A-EW3b   & 2018-05-22  & 0 & 1.0 & 2$\times$1325 & 1.15 & 0.7 & Gray &  GD140 \\
2018A-EW3b   & 2018-05-23  & 0 & 1.0 & 1325 & 1.21 & 0.8 & Gray &  GD140 \\
2018A-EW5   & 2018-06-05  & 0 & 1.0 & 3$\times$1325 & 1.17 & 0.8 & Gray &  Feige110 \\
2018A-NS6   & 2018-06-05  & 270 & 1.0 & 1325 & 1.31 & 0.8 & Gray &  Feige110 \\
2018A-NS6   & 2018-06-06  & 270 & 1.0 & 2$\times$1325 & 1.44 & 0.8-1.1 & Gray &  Feige110 \\
	\hline
	\end{tabular}
            \begin{tablenotes}
                \begin{small}
                \item {\it Notes:} 
                (1) Observation run. 
                (2) Observation date (year-month-day). 
                (3) Position angle (\grad) of the slit, as measured on the astrometerized image. 
                (4) Slit-width (arcsec). 
                (5) Exposure time (number of exposures $\times$ integration time, in seconds). 
                (6) Mean airmass of the three integrations. 
                (7) Seeing (arcsec). 
                (8) Night (G$=$grey or D$=$dark), clear skies. 
                (9) Standard star name.  
                The Principal investigator (PI) of the observing campaigns is R. González-Lópezlira              
                \end{small}
           \end{tablenotes}
        \label{tabla:observaciones}
    \end{small}    
\end{table*}

\section{Sample and data}

\begin{figure}
    \includegraphics[width=1\columnwidth]{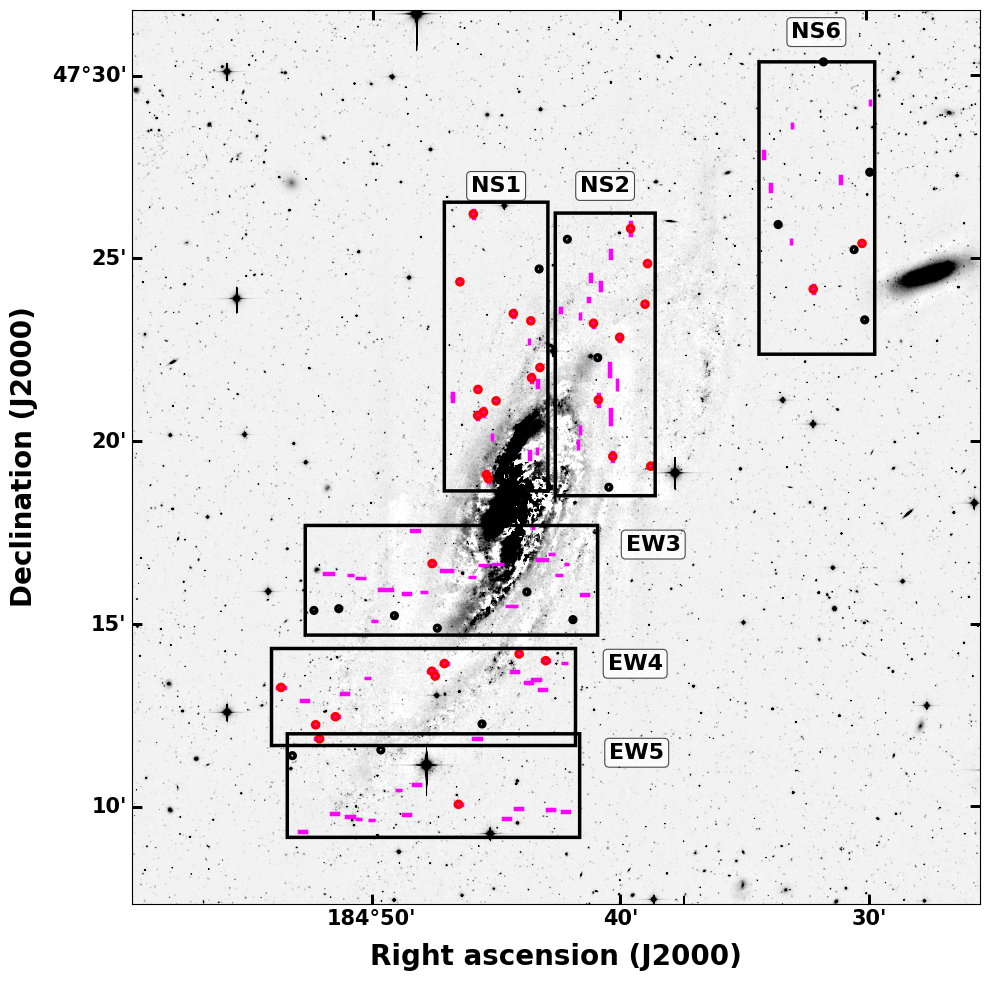}
    \caption{ 
    Footprints of the six MOS fields analysed in this work, projected on a CFHT $i^\prime$-band image of NGC~4258. The MOS fields are identified by the observing run codes listed in Table~\ref{tabla:observaciones}. GC candidates are marked with {\it red} circles.
    Slitlets that do not include GC candidates are shown in {\it magenta}; these correspond to H II regions and other filler targets, whose analysis is beyond the scope of this work. 
    }
    \label{figura:footprint} 
\end{figure}

G17 analysed Canada-France-Hawaii-Telescope (CFHT\footnote{\url{https://www.cfht.hawaii.edu/}})  $u^\ast$, $g^\prime$, $r^\prime$, $i^\prime$, and $K$s-band images of NGC~4258, derived from multi-pointing observations obtained with MegaCam (an optical camera with a one-square-degree field of view and 0.18~arcsec~per~pixel) and WIRCam (a Wide-field InfraRed Camera with a $20^\prime \times 20^\prime$ field of view and 0.3~arcsec~per~pixel).
A sample of 39 GC candidates was selected based on the $u^\ast i^\prime K$s colour–colour diagram \citep{Munoz:2014}. Subsequently, spectra of these candidates were obtained with the OSIRIS instrument on the 10.4-m GTC, using the MOS mode. This observational campaign included two runs, in 2017 and 2018, and consisted of six independent pointings. The footprints of these pointings are shown in Fig.~\ref{figura:footprint}, with the observational details for each pointing given in Table~\ref{tabla:observaciones}.

In these observational runs, the 39 GC candidates were targeted, along with a sample of H II regions \citep{courtes1993} and filler objects, which are not analysed here.
G19 analysed the MOS spectroscopic data obtained during the 2017 campaign and confirmed 16 candidates as GCs. 
For confirmation, they cross correlated the observed spectra with GC template spectrum. In the present work, we homogeneously analyses the GC spectra in the 2017 and 2018 campaigns using the method of  \citet[][hereafter L24]{Lomeli:2024}.

\citet[][hereafter L22]{Lomeli:2022} analysed {\sl HST}\footnote{\url{https://www.stsci.edu/hst}}
images of five nearby spiral galaxies, including NGC~4258, using multi-pointing observations obtained with the Advanced Camera for Surveys (ACS), in the $F435W$ ($B$), $F555W$ ($V$), and $F814W$ ($I$) bands, and with the Wide Field Camera 3 (WFC3), in the $F336W$ ($U$) band. In their work, the star cluster population was classified into two subpopulations: young, with ages around 2–3~Myr, and old, $\gtrsim$3~Gyr, based on the structural parameters obtained with SExtractor\footnote{\url{https://www.astromatic.net/software/sextractor}}
 \citep{Sextractor:1996}, i.e. {\sc fwhm}, {\sc area}, and {\sc ellipticity}, and an evolutionary parameter, the photometric colour.
The FoV of L22 on NGC~4258 includes 29 objects from G17, of which 23 meet the selection criteria adopted in L22 and are therefore included in the comparison (see L22 for further details on the catalogue comparison).
In addition to the spectral analysis, {\bf in this work} we analyse the structural parameters of GCs using {\sl HST}/ACS and/or WFC3 imaging, by fitting their surface brightness profiles (SBPs~mag~arcsec$^{-2}$) with dynamically motivated models \citep{CuevasOtahola2022}.

\begin{table*}  
\setlength\tabcolsep{2.5pt} 
\centering   
\caption{GC candidate sample and observed photometric and spectroscopic parameters.}
\begin{tiny}
\label{tabla:muestra}   
\begin{tabular}{l l l c c c r r r r l r r} 
\hline 
    &  RA(J2000) &  DEC(J2000)  & {\tiny $F814W_{0}$$^\ddagger$}  & {\tiny $(F435W-F814W)_{0}$$^\ddagger$}  &  v$_{\rm obs}$  & v$_{\rm obs,G19}$$^\dagger$ & RMS & S/N & Quality  &  Run$^\dagger$  & Type$^{\dagger}$   &  Type \\  
Name$^\ddagger$  & [Deg] &  [Deg]  & [mag]  &  [mag]  &  [km s$^{-1}$] & [km s$^{-1}$] &  [erg cm$^{-2}$ s$^{-1}$] &   &  &   & (G19)  & (Here)  \\  
 (1)   &  (2) &  (3)  & (4)  &  (5)  &  (6)  & (7) & (8) & (9) & (10)  &  (11) & (12) & (13) \\  
\hline 
GC7$\dagger$$\dagger$  &   184.73970   &   47.25841   &  18.77$\pm$0.01   &  1.95$\pm$0.02  &  196.02$\pm$30.57   &  --  --   &   1.98e-18    &   8.67   &   G   &   gtc18aob002\_object\_av\_wl\_cal\_ms18   &   0    &   GC?  \\  
GC15$\dagger$$\dagger$  &   184.71660   &   47.23350   &  19.31$\pm$0.01   &  1.86$\pm$0.02  &  530.53$\pm$30.40   &  324.00$\pm$72.60   &   8.81e-19    &   25.43   &   G   &   gtc17aob003\_spe30   &   GC    &   IAC  \\  
GC16$\dagger$$\dagger$  &   184.85780   &   47.20790   &  19.32$\pm$0.01   &  1.80$\pm$0.02  &  379.19$\pm$27.87   &  282.00$\pm$39.00   &   6.79e-19    &   32.06   &   G   &   gtc17aob003\_spe07   &   GC    &   IAC  \\  
GC20$\dagger$$\dagger$  &   184.75000   &   47.35200   &  19.44$\pm$0.01   &  1.67$\pm$0.01  &  724.41$\pm$30.20   &  662.20$\pm$69.60   &   7.92e-19    &   21.86   &   G   &   gtc17aob001\_spe21   &   GC    &   GC-IAC  \\  
GC22  &   184.80445   &   47.29292   &  19.50$\pm$0.01   &  1.78$\pm$0.02  &  260.27$\pm$28.73   &  --  --   &   1.37e-18    &   15.14   &   G   &   gtc18aob002\_object\_av\_wl\_cal\_ms10   &   0    &   GC  \\  
GC27$\dagger$$\dagger$  &   184.76240   &   47.34530   &  19.73$\pm$0.01   &  1.86$\pm$0.02  &  627.47$\pm$29.24   &  625.80$\pm$31.40   &   7.27e-19    &   16.95   &   G   &   gtc17aob001\_spe19   &   GC    &   GC  \\  
GC30$\dagger$$\dagger$  &   184.75850   &   47.34690   &  19.77$\pm$0.01   &  1.62$\pm$0.02  &  361.26$\pm$28.64   &  383.80$\pm$52.40   &   6.69e-19    &   18.32   &   G   &   gtc17aob001\_spe20   &   GC    &   IAC  \\  
GC43$\dagger$$\dagger$  &   184.78470   &   47.23220   &  19.93$\pm$0.01   &  1.75$\pm$0.02  &  427.43$\pm$29.38   &  257.90$\pm$47.50   &   6.07e-19    &   21.13   &   G   &   gtc17aob003\_spe18   &   GC    &   IAC-GC  \\  
GC45$\dagger$$\dagger$  &   184.76627   &   47.27163   &  19.97$\pm$0.01   &  2.13$\pm$0.03  &  344.87$\pm$27.49   &  --  --   &   1.09e-18    &   9.52   &   G   &   gtc18aob002\_object\_av\_wl\_cal\_ms15   &   0    &   GC?  \\  
GC46$\dagger$$\dagger$  &   184.79295   &   47.27779   &  19.98$\pm$0.01   &  1.62$\pm$0.02  &  357.05$\pm$30.35   &  307.90$\pm$96.20   &   1.19e-18    &   11.96   &   G   &   gtc18aob002\_object\_av\_wl\_cal\_ms12   &   GC    &   IAC  \\  
GC51  &   184.72190   &   47.36000   &  20.07$\pm$0.01   &  2.35$\pm$0.04  &  724.41$\pm$28.42   &  853.50$\pm$36.20   &   5.52e-19    &   13.67   &   G   &   gtc17aob001\_spe24   &   dwarf\_gal(?)    &   dwarf\_gal\_19  \\  
GC53  &   184.68120   &   47.35247   &  20.07$\pm$0.01   &  1.63$\pm$0.03  &  635.68$\pm$27.66   &  565.00$\pm$100.40   &   7.75e-19    &   8.16   &   G   &   gtc18aob001\_object\_av\_wl\_cal\_ms8   &   GC    &   GC  \\  
GC55$\dagger$$\dagger$  &   184.72660   &   47.38850   &  20.12$\pm$0.01   &  1.62$\pm$0.03  &  549.66$\pm$27.28   &  496.90$\pm$57.40   &   5.81e-19    &   11.39   &   G   &   gtc17aob001\_spe31   &   GC    &   GC  \\  
GC56  &   184.74888   &   47.27768   &  20.12$\pm$0.01   &  3.04$\pm$0.09  &  425.80$\pm$28.02   &  --  --   &   2.25e-18    &   4.95   &   {\bf B}   &   gtc18aob002\_object\_av\_wl\_cal\_ms17   &   0    &   -  \\  
GC58$\dagger$$\dagger$  &   184.75650   &   47.31830   &  20.18$\pm$0.01   &  1.71$\pm$0.02  &  349.76$\pm$24.88   &  260.10$\pm$68.70   &   7.25e-19    &   7.89   &   {\bf B}   &   gtc17aob001\_spe05   &   GC    &   GC  \\  
GC59  &   184.79310   &   47.22870   &  20.20$\pm$0.01   &  1.76$\pm$0.03  &  524.34$\pm$29.83   &  172.20$\pm$104.90   &   4.33e-19    &   22.06   &   G   &   gtc17aob003\_spe15   &   dwarf\_gal\_GC    &   IAC?  \\  
GC60  &   184.65934   &   47.43054   &  20.21$\pm$0.01   &  1.88$\pm$0.03  &  388.89$\pm$27.92   &  407.10$\pm$48.20   &   5.11e-19    &   14.45   &   G   &   gtc18aob001\_object\_av\_wl\_cal\_ms25   &   GC    &   GC  \\  
GC61  &   184.71870   &   47.22040   &  20.21$\pm$0.01   &  1.73$\pm$0.02  &  27.40$\pm$29.36   &  -209.30$\pm$47.90   &   4.68e-19    &   11.78   &   G   &   gtc17aob003\_spe29   &   star    &   star\_19  \\  
GC65  &   184.64966   &   47.39606   &  20.27$\pm$0.01   &  1.86$\pm$0.03  &  649.68$\pm$23.19   &  633.80$\pm$95.00   &   4.90e-19    &   10.97   &   G   &   gtc18aob001\_object\_av\_wl\_cal\_ms16   &   GC    &   GC?  \\  
GC75  &   184.73840   &   47.39180   &  20.44$\pm$0.01   &  2.14$\pm$0.04  &  433.59$\pm$28.62   &  338.7$\pm$48.3   &   4.01e-19    &   10.44   &   G   &   gtc17aob001\_spe32   &   GC    &   GC  \\  
GC93  &   184.85180   &   47.21850   &  20.73$\pm$0.01   &  1.64$\pm$0.03  &  319.20$\pm$28.71   &  12576.2$\pm$19.80   &   4.21e-19    &   12.78   &   G   &   gtc17aob003\_spe09   &   gal    &   Gal19  \\  
GC100  &   184.66676   &   47.38092   &  20.81$\pm$0.01   &  1.96$\pm$0.05  &  151.00$\pm$27.96   &  220.90$\pm$78.10   &   5.31e-19    &   6.62   &   G   &   gtc18aob001\_object\_av\_wl\_cal\_ms12   &   GC    &   GC  \\  
GC108  &   184.73450   &   47.23660   &  20.87$\pm$0.01   &  1.91$\pm$0.04  &  286.01$\pm$29.06   &  315.90$\pm$51.70   &   4.05e-19    &   12.36   &   G   &   gtc17aob003\_spe26   &   GC    &   GC  \\  
GC124  &   184.79090   &   47.22650   &  21.04$\pm$0.02   &  1.57$\pm$0.04  &  290.71$\pm$29.56   &  400.30$\pm$101.40   &   5.63e-19    &   10.25   &   G   &   gtc17aob003\_spe16   &   dwarf\_gal\_GC    &   IAC?  \\  
GC127  &   184.68444   &   47.38734   &  21.08$\pm$0.02   &  1.72$\pm$0.04  &  447.41$\pm$28.77   &  432.50$\pm$66.50   &   4.84e-19    &   7.73   &   G   &   gtc18aob001\_object\_av\_wl\_cal\_ms13   &   GC    &   GC\_19  \\  
GC142  &   184.72050   &   47.36720   &  21.25$\pm$0.02   &  1.66$\pm$0.04  &  724.41$\pm$25.61   &  779.40$\pm$82.30   &   3.73e-19    &   6.81   &   G   &   gtc17aob001\_spe26   &   GC    &   GC\_19  \\  
GC143  &   184.69338   &   47.39073   &  21.25$\pm$0.02   &  1.72$\pm$0.05  &  797.01$\pm$27.86   &  --  --   &   4.55e-19    &   7.36   &   {\bf B}   &   gtc18aob001\_object\_av\_wl\_cal\_ms14   &   0    &   IAC-GC?  \\  
GC156  &   184.72610   &   47.36250   &  21.41$\pm$0.02   &  2.08$\pm$0.07  &  627.47$\pm$23.85   &  543.60$\pm$53.70   &   3.92e-19    &   4.12   &   {\bf B}   &   gtc17aob001\_spe25   &   dwarf\_gal\_GC    &   dwarf\_gal\_19  \\  
GC176  &   184.71919   &   47.27972   &  21.55$\pm$0.03   &  2.30$\pm$0.13  &  1120.39$\pm$25.27   &  --  --   &   8.36e-19    &   2.84   &   {\bf B}   &   gtc18aob002\_object\_av\_wl\_cal\_ms21   &   0    &   LOW  \\  
GC225  &   184.75530   &   47.31660   &  --  --   &  --    --  &   7288.27$\pm$23.14   &  577.30$\pm$49.40   &   7.72e-19   &   4.30   &   G   &   gtc17aob001\_spe04   &   GC   &   GC\_19   \\  
GC226  &   184.77950   &   47.35380   &  --  --   &  --    --  &   --   &  43004.90$\pm$31.10   &   1.07e-18   &   10.48   &   G   &   gtc17aob001\_spe22   &   gal   &   gal\_19   \\  
GC227  &   184.76220   &   47.35720   &  --  --   &  --    --  &   433.59$\pm$26.56   &  608.30$\pm$23.60   &   9.77e-19   &   8.08   &   G   &   gtc17aob001\_spe23   &   GC   &   GC   \\  
GC228  &   184.72780   &   47.37920   &  --  --   &  --    --  &   -314.10$\pm$28.73   &  -199.30$\pm$14.60   &   1.21e-18   &   17.52   &   G   &   gtc17aob001\_spe28   &   star   &   star\_19   \\  
GC229  &   184.77440   &   47.40630   &  --  --   &  --    --  &   724.41$\pm$29.65   &  750.70$\pm$49.70   &   1.48e-18   &   23.31   &   G   &   gtc17aob001\_spe35   &   dwarf\_gal\_GC   &   dwarf\_gal\_19   \\  
GC230  &   184.76540   &   47.43720   &  --  --   &  --    --  &   449.54$\pm$29.83   &  470.20$\pm$158.10   &   3.15e-19   &   14.59   &   G   &   gtc17aob001\_spe41   &   dwarf\_gal\_GC   &   dwarf\_gal\_19   \\  
GC231  &   184.89440   &   47.22120   &  --  --   &  --    --  &   439.44$\pm$28.16   &  401.20$\pm$66.60   &   5.65e-19   &   16.42   &   G   &   gtc17aob003\_spe01   &   GC   &   IAC?   \\  
GC232  &   184.87110   &   47.20420   &  --  --   &  --    --  &   336.65$\pm$26.72   &  219.50$\pm$17.10   &   9.15e-19   &   37.2   &   G   &   gtc17aob003\_spe04   &   GC   &   IAC   \\  
GC233  &   184.86850   &   47.19780   &  --  --   &  --    --  &   460.18$\pm$24.86   &  505.50$\pm$72.80   &   4.04e-19   &   16.58   &   G   &   gtc17aob003\_spe05   &   GC   &   IAC   \\  
GC234  &   184.83650   &   47.22560   &  --  --   &  --    --  &   142.77$\pm$33.95   &  104927.0$\pm$0.0   &   5.36e-19   &   8.95   &   G   &   gtc17aob003\_spe11   &   gal   &   gal\_19   \\  
GC235  &   184.70420   &   47.23250   &  --  --   &  --    --  &   336.65$\pm$26.77   &  38418.30$\pm$46.60   &   3.79e-19   &   4.12   &   {\bf B}   &   gtc17aob003\_spe32   &   gal(?)   &   gal\_19   \\  
GC236  &   184.64589   &   47.32222   &  --  --   &  --    --  &   470.19$\pm$23.68   &  585.20$\pm$70.90   &   6.39e-19   &   6.66   &   G   &   gtc18aob001\_object\_av\_wl\_cal\_ms2   &   GC   &   YSC?   \\  
GC237  &   184.67148   &   47.32667   &  --  --   &  --    --  &   453.24$\pm$30.19   &  488.90$\pm$35.90   &   7.50e-19   &   19.54   &   G   &   gtc18aob001\_object\_av\_wl\_cal\_ms3   &   GC   &   GC   \\  
GC238  &   184.69358   &   47.33883   &  --  --   &  --    --  &   639.37$\pm$27.55   &  --  --   &   9.50e-19   &   10.51   &   G   &   gtc18aob001\_object\_av\_wl\_cal\_ms6   &   0   &   YSC?   \\  
GC239  &   184.67318   &   47.34497   &  --  --   &  --    --  &   495.4$\pm$27.46   &  --  --   &   5.81e-19   &   6.15   &   {\bf B}   &   gtc18aob001\_object\_av\_wl\_cal\_ms7   &   0   &   YSC?   \\  
GC240  &   184.66853   &   47.35954   &  --  --   &  --    --  &   542.11$\pm$27.98   &  --  --   &   1.36e-18   &   11.92   &   G   &   gtc18aob001\_object\_av\_wl\_cal\_ms9   &   0   &   -   \\  
GC241  &   184.67353   &   47.36644   &  --  --   &  --    --  &   -158.82$\pm$21.15   &  --  --   &   3.76e-19   &   3.37   &   {\bf B}   &   gtc18aob001\_object\_av\_wl\_cal\_ms10   &   0   &   NO   \\  
GC242  &   184.68775   &   47.39806   &  --  --   &  --    --  &   360.55$\pm$23.20   &  --  --   &   3.58e-19   &   3.00   &   {\bf B}   &   gtc18aob001\_object\_av\_wl\_cal\_ms17   &   0   &   NO   \\  
GC243  &   184.67951   &   47.40430   &  --  --   &  --    --  &   1696.36$\pm$20.70   &  --  --   &   8.14e-19   &   1.68   &   {\bf B}   &   gtc18aob001\_object\_av\_wl\_cal\_ms19   &   0   &   NO   \\  
GC244  &   184.64795   &   47.41459   &  --  --   &  --    --  &   556.36$\pm$29.13   &  576.60$\pm$31.10   &   9.73e-19   &   31.54   &   G   &   gtc18aob001\_object\_av\_wl\_cal\_ms22   &   GC   &   GC   \\  
GC245  &   184.65934   &   47.43054   &  --  --   &  --    --  &   --  --   &  --  --   &   7.09e-19   &   2.99   &   {\bf B}   &   gtc18aob001\_object\_av\_wl\_cal\_ms27   &   0   &   NO   \\  
GC246  &   184.84083   &   47.27121   &  --  --   &  --    --  &   446.54$\pm$22.41   &  --  --   &   6.16e-18   &   1.09   &   {\bf B}   &   gtc18aob002\_object\_av\_wl\_cal\_ms5   &   0   &   NO   \\  
GC247  &   184.83177   &   47.25153   &  --  --   &  --    --  &   236.01$\pm$22.89   &  -530.50$\pm$32.80   &   3.27e-18   &   3.46   &   {\bf B}   &   gtc18aob002\_object\_av\_wl\_cal\_ms6   &   ?   &   LOW   \\  
GC248  &   184.82432   &   47.26604   &  --  --   &  --    --  &   440.86$\pm$27.08   &  --  --   &   2.03e-18   &   9.66   &   G   &   gtc18aob002\_object\_av\_wl\_cal\_ms7   &   0   &   YSC?   \\  
GC249  &   184.75853   &   47.27722   &  --  --   &  --    --  &   619.84$\pm$30.12   &  --  --   &   1.35e-18   &   21.04   &   G   &   gtc18aob002\_object\_av\_wl\_cal\_ms16   &   0   &   YSC?   \\  
GC250  &   184.74888   &   47.27768   &  --  --   &  --    --  &   446.66$\pm$26.92   &  --  --   &   1.42e-18   &   3.86   &   G   &   gtc18aob002\_object\_av\_wl\_cal\_ms17b   &   0   &   NO   \\  
GC251  &   184.71258   &   47.28213   &  --  --   &  --    --  &   269.42$\pm$24.74   &  --  --   &   1.67e-18   &   1.72   &   G   &   gtc18aob002\_object\_av\_wl\_cal\_ms22   &   0   &   LOW   \\  
GC252  &   184.84245   &   47.16134   &  --  --   &  --    --  &   453.24$\pm$30.53   &  --  --   &   9.85e-19   &   16.1   &   G   &   gtc18aob007\_object\_av\_wl\_cal\_ms7   &   0   &   HZ   \\  
GC253  &   184.83390   &   47.16079   &  --  --   &  --    --  &   937.81$\pm$19.48   &  --  --   &   4.68e-19   &   0.96   &   {\bf B}   &   gtc18aob007\_object\_av\_wl\_cal\_ms8   &   0   &   NO   \\  
GC254  &   184.80369   &   47.17707   &  --  --   &  --    --  &   416.03$\pm$29.34   &  --  --   &   5.96e-19   &   7.83   &   G   &   gtc18aob007\_object\_av\_wl\_cal\_ms12   &   0   &   HZ   \\  
GC255  &   184.77520   &   47.16801   &  --  --   &  --    --  &   126.69$\pm$27.86   &  169.10$\pm$76.20   &   4.83e-19   &   11.68   &   G   &   gtc18aob007\_object\_av\_wl\_cal\_ms14   &   GC   &   GC   \\  
GC256  &   184.74966   &   47.15754   &  --  --   &  --    --  &   942.44$\pm$30.52   &  --  --   &   6.93e-19   &   12.67   &   G   &   gtc18aob007\_object\_av\_wl\_cal\_ms17   &   0   &   NO   \\  
GC257  &   184.74280   &   47.16131   &  --  --   &  --    --  &   -229.66$\pm$29.97   &  --  --   &   4.11e-19   &   8.71   &   G   &   gtc18aob007\_object\_av\_wl\_cal\_ms18   &   0   &   NO   \\  
GC258  &   184.73495   &   47.16611   &  --  --   &  --    --  &   250.42$\pm$29.39   &  268.50$\pm$60.70   &   3.83e-19   &   15.64   &   G   &   gtc18aob007\_object\_av\_wl\_cal\_ms19   &   ?   &   IAC   \\  
GC259  &   184.71318   &   47.16552   &  --  --   &  --    --  &   -167.55$\pm$20.39   &  --  --   &   5.10e-19   &   3.10   &   {\bf B}   &   gtc18aob007\_object\_av\_wl\_cal\_ms20   &   0   &   star?   \\  
GC260  &   184.70153   &   47.16480   &  --  --   &  --    --  &   535.58$\pm$29.23   &  355.50$\pm$81.50   &   7.18e-19   &   22.63   &   G   &   gtc18aob007\_object\_av\_wl\_cal\_ms21   &   ?   &   IAC   \\  
GC261  &   184.53634   &   47.39567   &  --  --   &  --    --  &   -37.70$\pm$29.34   &  --  --   &   8.70e-19   &   11.38   &   G   &   gtc18aob008\_object\_av\_wl\_cal\_ms4   &   0   &   ?   \\  
GC262  &   184.53634   &   47.40278   &  --  --   &  --    --  &   797.52$\pm$26.83   &  789.10$\pm$53.20   &   8.96e-19   &   9.05   &   G   &   gtc18aob008\_object\_av\_wl\_cal\_ms6   &   GC   &   GC   \\  
GC263  &   184.52139   &   47.41079   &  --  --   &  --    --  &   834.12$\pm$24.17   &  --  --   &   4.54e-19   &   1.24   &   {\bf B}   &   gtc18aob008\_object\_av\_wl\_cal\_ms7   &   0   &   NO   \\  
GC264  &   184.53681   &   47.41404   &  --  --   &  --    --  &   543.43$\pm$24.10   &  --  --   &   6.41e-19   &   2.12   &   {\bf B}   &   gtc18aob008\_object\_av\_wl\_cal\_ms8   &   0   &   NO   \\  
GC265  &   184.50335   &   47.42356   &  --  --   &  --    --  &   446.0$\pm$22.92   &  516.50$\pm$74.40   &   3.86e-19   &   4.21   &   G   &   gtc18aob008\_object\_av\_wl\_cal\_ms11   &   GC?   &   GC?   \\  
GC266  &   184.53556   &   47.42773   &  --  --   &  --    --  &   685.16$\pm$18.80   &  --  --   &   4.14e-19   &   0.16   &   {\bf B}   &   gtc18aob008\_object\_av\_wl\_cal\_ms12   &   0   &   NO   \\  
GC267  &   184.50042   &   47.44550   &  --  --   &  --    --  &   -73.39$\pm$29.30   &  --  --   &   5.81e-18   &   19.10   &   G   &   gtc18aob008\_object\_av\_wl\_cal\_ms15   &   0   &   star?   \\  
GC268  &   184.56503   &   47.44912   &  --  --   &  --    --  &   -72.2$\pm$26.48   &  --  --   &   2.28e-18   &   2.80   &   {\bf B}   &   gtc18aob008\_object\_av\_wl\_cal\_ms16   &   0   &   HZ   \\  
GC269  &   184.51780   &   47.45289   &  --  --   &  --    --  &   631.68$\pm$23.88   &  --  --   &   3.99e-19   &   3.54   &   {\bf B}   &   gtc18aob008\_object\_av\_wl\_cal\_ms17   &   0   &   LOW   \\  
GC270  &   184.56947   &   47.46426   &  --  --   &  --    --  &   665.56$\pm$0.00   &  --  --   &   3.57e-19   &   1.84   &   {\bf B}   &   gtc18aob008\_object\_av\_wl\_cal\_ms20   &   0   &   NO   \\  
GC271  &   184.49066   &   47.47106   &  --  --   &  --    --  &   30.99$\pm$25.66   &  --  --   &   4.10e-19   &   7.05   &   {\bf B}   &   gtc18aob008\_object\_av\_wl\_cal\_ms21   &   0   &   star?   \\  
GC272  &   184.55036   &   47.47743   &  --  --   &  --    --  &   483.16$\pm$29.38   &  --  --   &   1.33e-18   &   13.53   &   G   &   gtc18aob008\_object\_av\_wl\_cal\_ms22   &   0   &   HZ   \\  
GC273  &   184.51491   &   47.48257   &  --  --   &  --    --  &   468.87$\pm$27.08   &  --  --   &   6.39e-19   &   7.54   &   {\bf B}   &   gtc18aob008\_object\_av\_wl\_cal\_ms23   &   0   &   star?   \\  
GC274  &   184.49778   &   47.48790   &  --  --   &  --    --  &   -138.25$\pm$24.60   &  --  --   &   4.21e-19   &   3.13   &   {\bf B}   &   gtc18aob008\_object\_av\_wl\_cal\_ms25   &   0   &   star?   \\  
GC275  &   184.55240   &   47.49473   &  --  --   &  --    --  &   36.87$\pm$27.85   &  --  --   &   5.14e-19   &   8.98   &   G   &   gtc18aob008\_object\_av\_wl\_cal\_ms27   &   0   &   star?   \\  
\hline
\end{tabular}   
\begin{scriptsize} 
\begin{tablenotes}
\begin{small}
\item {\it Columns:} 
(1) GC candidate name from L22. 
(2,3) Right ascension and declination coordinates (J2000). 
(4) $I$-magnitude from HST-$F814W$ band corrected for galactic extinction.
(5) Colour $(F435W-F814W)_{0}$, corrected for galactic extinction.
(6, 7) Observed mean velocity estimated here and in G19. 
(8,9) RMS and (S/N)/pixel measured at 4190~\AA\ in the continuum. 
(10) Quality (Q) parameter of spectra was assigned by visual inspection: B=bad, M=medium, G=good.
(11) Observation run for each GC candidate.
(12,13) Object clasification, including: GC, stars, foreground galaxies and dwarf-galaxies from G19, (column 12) and the classification and reclassification made here (column 13).
{$^\dagger$ Values from G19.}
{$^\ddagger$ Values from L22.}
{$\dagger$$\dagger$ GAIA confirmed extragalactic objects.}
\end{small}
\end{tablenotes}
\end{scriptsize}
\end{tiny}
\end{table*}

\subsection{Spectroscopic observational details}

Spectroscopic observations were carried out with the OSIRIS spectrograph at the Nasmyth-B focus, using the R1000B grism with a slit width of 1.0~arcsec;
the spectral range covered extends from 3700 to 7500~\AA, with a resolution of $\sim$7~\AA\ measured at $\lambda_{\rm C}=5455$~\AA.
The selected observing mode had a binning of 2$\times$2, which yields a spatial scale of 0.254~arcsec~pixel$^{-1}$ (along the spatial axis) and a spectral sampling of $\sim$2~\AA~pixel$^{-1}$ (along the dispersion axis). 

A detailed description of the 2017-A observation campaign is provided in G19, while a brief summary is given below. Spectra were obtained in two fields located, respectively, north (NS1) and south (EW4) of the minor axis of NGC~4258. Their centres were, respectively,
RA = 12h18m52.10s, Dec = +47$\degr19\arcmin51\farcs8$ (J2000.0), and
RA = 12h19m27.17s, Dec = +47$\degr13\arcmin16\farcs4$ (J2000.0).
The NS1 field was oriented north–south, with the dispersion axis running east–west; conversely, the EW4 field was oriented east–west, with the dispersion axis along the north–south direction. A FoV of $7.5^\prime \times 3.0^\prime$ (smaller than the maximum possible $7.5^\prime \times 6.0^\prime$ offered by OSIRIS for slitlet placement) was used in each of the two pointings in order to ensure that the complete spectral range of 3700~\AA--7500~\AA\ was covered for all observed targets.
Observational campaign specifications, such as observation run (column 1), PI (column 2), observation date (column 3), slit position angle (column 4), slit width in arcsec (column 5), exposure time (column 6), air mass (column 7), seeing in arcsec (column 8), sky conditions (column 9), and standard stars (column 10) are listed in Table~\ref{tab:example_table}.

Table~\ref{tabla:muestra} lists the photometric and spectroscopic parameters of the spectroscopic sample,
including object IDs, (column 1), coordinates (RA, Dec) in the J2000 epoch are tabulated in columns (2-3), the $F814W$ magnitude (column 4), and the $(F435W-F814W)_{0}$ colour (column 5) are taken from L22,
the observed heliocentric line-of-sight velocity, estimated here (column 6) and in G19 (column 7), as well as the root-mean-square (RMS; column 8) and the signal-to-noise ratio per pixel ((S/N)/pixel; column 9)
of the continuum, measured in 
in a featureless region of our spectra using a 20~\AA\ window at 4190~\AA. 
The spectra were visually inspected to ensure that the spectral features typical of old stellar populations can be easily identified. Following the criteria described in L24 (see Section 2.3 and Figure 3), we assigned a spectral quality index of good (G) or bad (B) to each spectrum; in particular, a G-quality spectrum requires a continuum S/N $\geq 10$ per pixel at the chosen reference wavelength (4190 Å) and S/N $\geq 3$ over the wavelength range of 3800 to 5600 Å. All spectra with S/N $<$ 10, and some spectra with S/N $\geq$ 10, are assigned a B-quality if the sky-subtracted spectrum showed unphysical continuum shape (e.g. wavy nature, negative fluxes etc.), or the object was near the edge of a slitlet, in which case the curvature in the spectral tracing limited the usable range below the targeted wavelength range. Only the G-quality spectra are used for further analysis.
Also listed are the observing run of each spectrum (column 11), the object classification (column 12) from G19 (GC, star, foreground galaxy, or dwarf galaxy), and the classification or reclassification performed here (column 13).

To separate Galactic stars from extragalactic sources, we use proper motions from the Gaia Data Release 3 (Gaia DR3; \citealt{GAIADR3:2021}), centered on NGC~4258.\footnote{For the target selection of the 2017-A and 2018-A observing runs, an initial rejection of stars was performed based on the $u^\ast i^\prime K$s diagram and on the source structural parameters. Galactic stars inhabit a band that crosses the diagram diagonally, roughly from ($u^\star - i^\prime$) = 1.0, ($i^\prime - K$s) = $-1.0$, to ($u^\star - i^\prime$) = 3.5, ($i^\prime - K$s) = 0.1; they are also decidedly point-like.}
Following previous works (\citealt{Voggel:2020}; \citealt{Buzzo:2022}; \citealt{Lomeli:2025}), we use the signal-to-noise ratio of the proper motion ($\mathrm{S/N}_\mu$), defined as:

\begin{equation}
   \mathrm{S/N}_\mu =\sqrt{\mu_{RA}^{2}+\mu_{DEC}^{2}} /  \sqrt{\sigma\mu_{RA}^{2}+\sigma\mu_{DEC}^{2}},
    \label{equ:prichet}
\end{equation}

\noindent where $\mu_{\mathrm{RA}}$ and $\mu_{\mathrm{DEC}}$ are the proper motions in right ascension and declination, and $\sigma_{\mu_{\mathrm{RA}}}$ and $\sigma_{\mu_{\mathrm{DEC}}}$ are their respective uncertainties.
Genuine stars are expected to have $\mathrm{S/N}_\mu > 3$, indicating significant proper motion, while extragalactic sources are expected to have proper motions statistically consistent with zero (i.e. $\mu \sim 0$ within 3$\sigma$ uncertainties).
In a cross-match between Gaia proper motions and our catalogue, 11 sources were identified (objects marked with a $\dagger\dagger$ symbol in Table~\ref{tabla:muestra}). The positional uncertainty for the cross-match is the mean of the ({\sc ra,dec}) coordinate errors from the Gaia catalogue ($\sim$0.7~arcsec). All matched objects have $\mathrm{S/N}_\mu < 3$, consistent with the proper-motion measurements of extragalactic sources.

\subsection{Data reduction and spectral extraction}

\begin{figure} %
    \includegraphics[height=4.5cm,width=8.5cm]{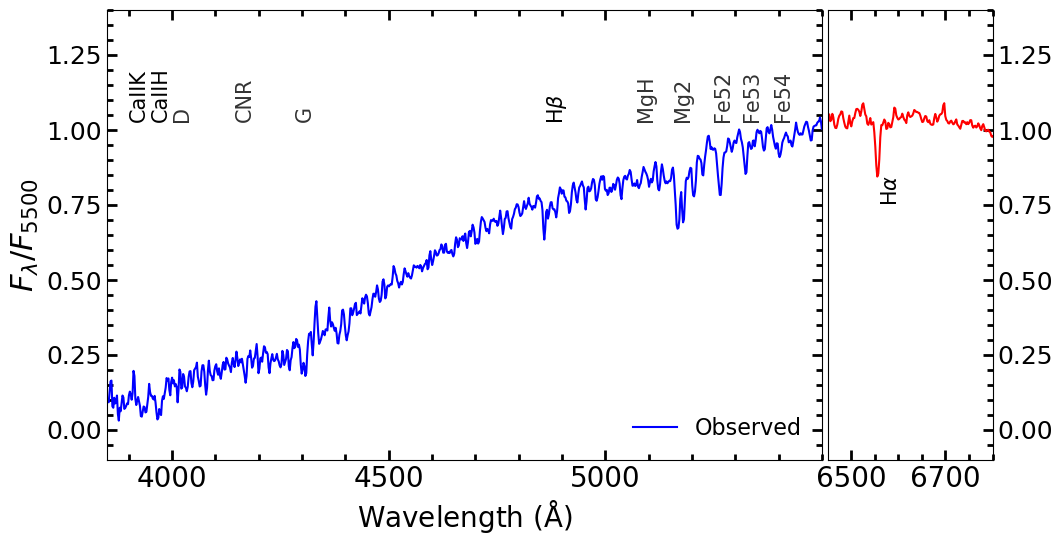}
    \caption{
    Spectrum of the GC candidate GC228. The observed flux, normalized at 5500~{\AA}, is shown over two wavelength ranges: (left) 3900–6000~{\AA} (blue line) and (right) 6450–6800~{\AA} (red line). The expected locations of several prominent absorption features are indicated.    
    }
    \label{figura:espectro_observado}
\end{figure}

The data obtained during the 2017-A observing campaign were reduced using GTCMOS\footnote{\url{https://www.inaoep.mx/~ydm/gtcmos/gtcmos.html}}, a dedicated pipeline designed for the reduction of OSIRIS/GTC observational blocks (OBs). The main reduction steps include: (i) combining the two CCD frames into a single mosaic; (ii) bias subtraction; (iii) wavelength calibration; and (iv) flux calibration using standard stars (see column 10 of Table~\ref{tabla:observaciones}).
Wavelength calibration was performed for each slitlet using arc-lamp exposures taken with the same slit mask as the science observations. The final output is a set of two-dimensional spectra corrected for geometric distortions and calibrated in both wavelength and flux. The reduction and extraction procedures we followed were analogous to those described in detail by \citet{Mauricio:2016}.

Hence, each of the 80 spectra was extracted interactively using the IRAF task $apall$. In all cases, the continuum was strong enough to allow reliable tracing of the spectrum. The extraction of the spectra was carried out using a fixed window size of $\sim$4~pixel (1~arcsec) centred on the trace axis. For each object, a sky+background spectrum was extracted in windows of 3 to 6 pixel widths on each side of the object; this spectrum was then scaled to the size of the object extraction window and subtracted to obtain the pure GC spectrum.
For MOS observations, the background window was chosen in slitlets specifically reserved for that purpose when the slitlet containing the object did not have sufficient background pixels. In either case, we ensured, by visual inspection of the HST/ACS multiband images, that the surface brightness of the disc in the region selected for the extraction of the sky+background spectrum was as close as possible to that in the vicinity of the target GC.

In Fig.~\ref{figura:espectro_observado}, we present the extracted spectrum of the GC candidate GC228, highlighting prominent absorption features. For clarity, the spectrum is divided into two segments: the blue region (3900–6000~\AA), which contains most characteristic lines (Ca II K, Ca II H, CN$_{\rm R}$, G band, MgH, Mg2, Mgb, Fe52, Fe53, and Fe54), and a red window (6450–6800~\AA)
where the H$\alpha$ line is visible. The intermediate region is omitted owing to the absence of significant features. Radial velocities were derived from the H$\alpha$ and H$\beta$ lines, and all spectra shown are set in the rest frame, corrected for Doppler shifts using the measured average velocity.

\subsection{Final sample details}
\label{seccion:sample_final}

G17 identified 39 GC candidates in NGC~4258 based on CFHT imaging covering approximately one square degree. Two spectroscopic campaigns conducted in 2017 and 2018 targeted the full candidate sample, resulting in the spectroscopic confirmation of 17 GCs, as reported in G19. In this work, we analyse the remaining candidates from G17, deriving reliable age and metallicity estimates from the spectroscopic data (see Section~\ref{seccion:analisis}).
We make use of complementary {\sl HST} photometric data for 226 GC candidates from L22, including 29 objects from G17, which primarily sample the disc region of NGC~4258.

To better characterise the GC system of NGC~4258, we summarise the main properties and limitations of the two samples. Using radial velocity measurements to remove contaminants, G17 estimated a total GC population of 105 objects based on a comparison with the MW GC system \citep{Kissler:1999}. However, confusion due to unresolved stars and the limited spatial resolution of the CFHT data hindered the detection of compact clusters, particularly in the bulge and spiral arms, preventing the application of standard radial extrapolation methods. By contrast, the {\sl HST}-based photometric study of L22, while limited in spatial coverage, identified nearly 226~GC candidates and inferred a total GC population of $\sim$500 clusters\footnote{The total number of GCs was estimated after correcting for contamination by reddened SSCs and for incompleteness in both luminosity and spatial coverage (see L22 for details).} after accounting for incompleteness and contamination.

\begin{figure} 
    \includegraphics[width=0.80\columnwidth]{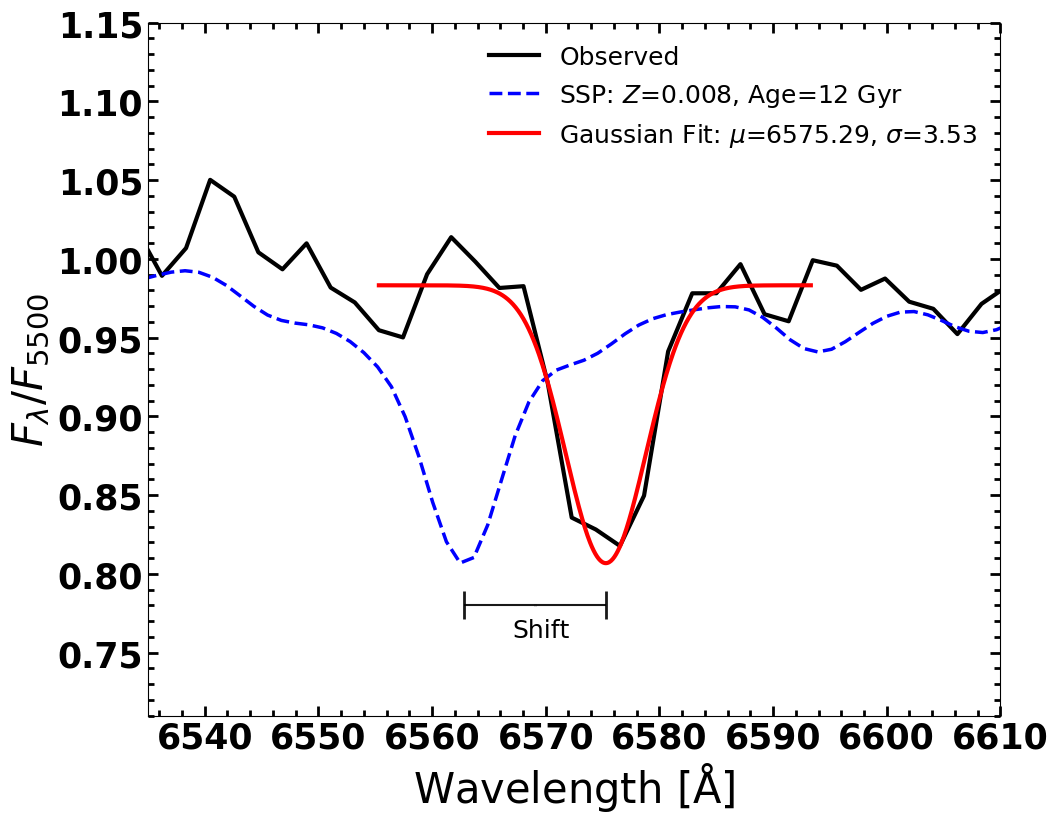}
    \includegraphics[width=0.78\columnwidth]{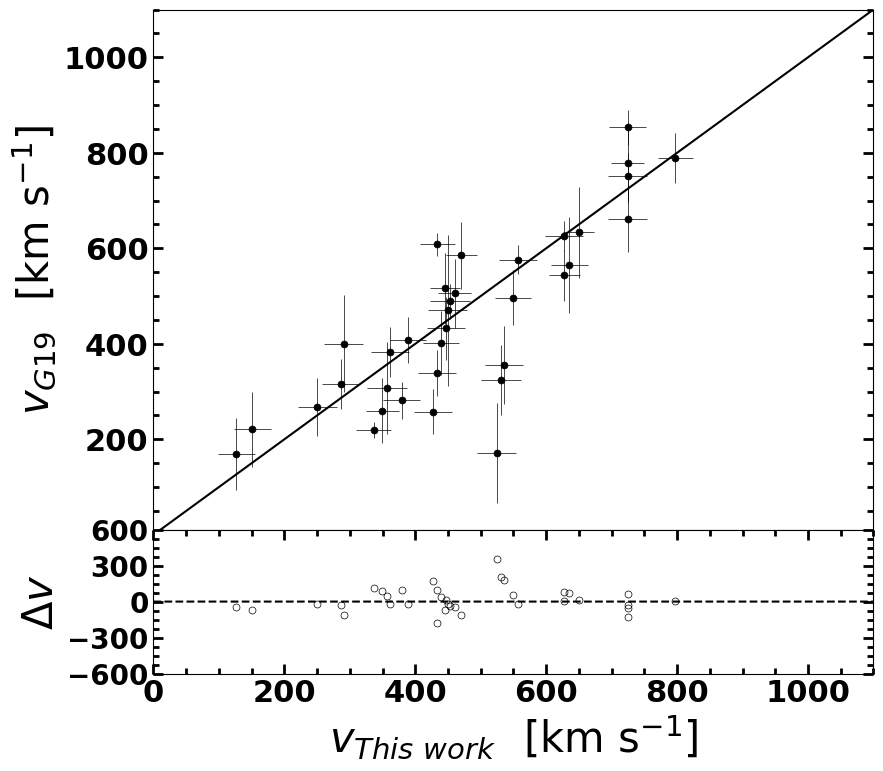}    
    \caption{
    {\it Top panel:} Example of a Doppler-shifted \ha\ absorption line.
    {\it Solid black line:} observed spectrum;
    {\it dashed blue line:} rest-frame spectrum;
    {\it solid red line:} Gaussian fit to the H$\alpha$ line.
    {\it Bottom panel:} comparison between velocity estimates in this work, 
    and those in G19 (Y-axis), who used the {\sc rvsao} package \citep[][]{Kurtz:1998} within {\sc iraf}.
    The  {\it solid black line} represents the identity relation (X $=$ Y), while the bottom panel shows the residuals; the {\it dashed black lines} indicate where the velocity difference is zero. 
    }  
    \label{figura:doppler_velocity} 
\end{figure}

\section{Analysis}
\label{seccion:analisis}

In this section, we analyse the structural parameters of the GC sample using {\sc nProFit} \citep{CuevasOtahola2022}. Subsequently, we determine the spectroscopic metallicities and ages of the GCs based on the available spectral data.
The methods used to estimate metallicities and ages are described in detail in L24 and in \citet[][S25 hereafter]{Miguel:2025}. A brief summary of the methodology is provided below.
Additionally, by analysing the radial velocities of the objects, we assess whether the GCs likely belong to NGC~4258. We begin this section by deriving the radial velocities.

\subsection{{\bf Heliocentric radial velocity}}
\label{sec:rad_velo}

Building on the methodology presented in L24, we developed {\sc IspecFit} (INAOE Spectral Fitting), a Python tool for estimating metallicities and ages of GCs. 
Radial velocities are derived from the Doppler shift of the observed spectra relative to template spectra of simple stellar population (SSP) models:
$v = c \left( \frac{\lambda_{\rm obs} - \lambda_{\rm rest}}{\lambda_{\rm rest}} \right)$.
To estimate the radial velocity of the GC candidates, we average the values obtained from their Balmer lines (H$\alpha$, H$\beta$, and, in some cases, H$\gamma$).
The top panel of Fig.~\ref{figura:doppler_velocity} illustrates the shift of the observed H$\alpha$ line ({\it black line}) for a representative GC, together with a Gaussian fit ({\it red line}) and the corresponding rest-frame position from an SSP model ($Z = 0.008$, age = 12 Gyr; {\it dashed blue line}).
The radial velocities for all spectroscopic observations are listed in Table~\ref{tabla:muestra}, column (6). Velocity uncertainties were derived from 1000 Monte Carlo simulations, with the flux RMS errors used as the Gaussian noise standard deviation for the fitted lines.

We compare our velocity estimates with those from G19, which were obtained using the {\sc rvsao} package \citep[][]{Kurtz:1998} within {\sc iraf}. The {\sc rvsao} package derives heliocentric radial velocities using Fourier cross-correlation.
In Fig.~\ref{figura:doppler_velocity}, bottom panel, we present a comparison between the velocities estimated with the updated implementation of {\sc {\sc IspecFit}} and those reported in G19.
In most cases, the estimated velocities are consistent with those obtained with {\sc rvsao}, within the uncertainties.

\begin{figure*}
    \centering    \includegraphics[width=0.85\linewidth]{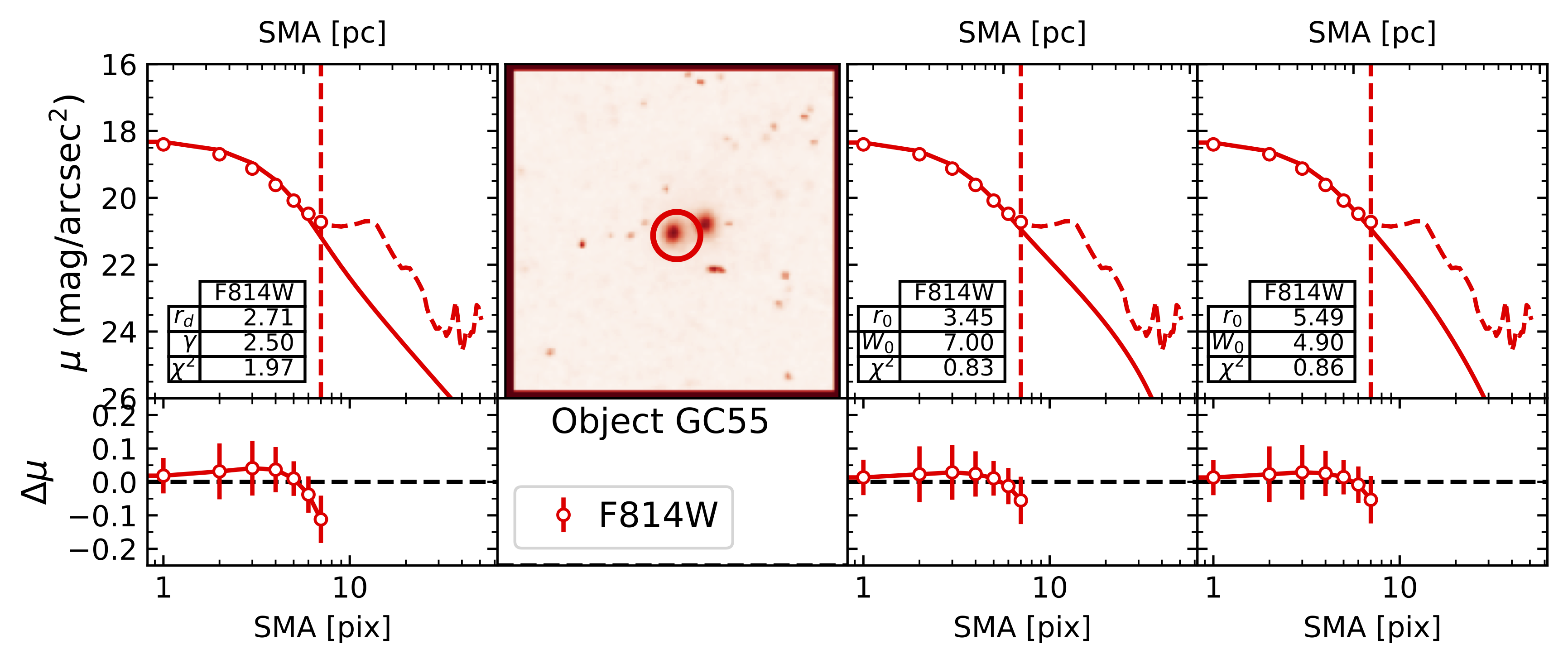}
    \caption{Fits to the surface brightness profile of the source 
    GC55, as a function of the semi-mayor axis, from an {\sl HST} ACS image in the F814W band, obtained with {\sc nProFit} \citep{CuevasOtahola2022}.
    In the top-left, top-centre, and top-right plots, empty red circles show the background-subtracted, azimuthally averaged SBPs~mag~arcsec$^{-2}$, extracted via isophotal fitting.    
    The {\it vertical dashed lines} mark the fitting radius, computed by  {\sc nProFit} to 
    avoid contamination of the overall profile by extraneous sources; the profile beyond the fitting radius is shown with dashed lines. 
    The {\it solid lines} display the best-fitting Moffat-EFF (left panel), King (third panel) and Wilson (right panel) profiles. 
    The parameters derived from the fits are summarised in the corresponding insets for each model.       
    The bottom panels show the fitting residuals. The second panel shows a snapshot of the object GC55, with a red circle marking the fitting radius. 
    }
    \label{fig:nprofit_example}
\end{figure*}


\subsection{Structural parameters} 
\label{seccion:structural_para}

The dynamical evolution of star clusters is expected to leave a measurable imprint on their density profiles, with older clusters typically exhibiting tidally truncated profiles, whereas younger systems tend to display more extended, non-truncated structures.
GCs, which are tidally limited and evolved, are in general well represented by King profiles \citep{King1966}. These are formulated in terms of the concentration index $c$ and provide insights into the size and evolutionary stage of a cluster, in terms of its central region and density structure. On the other hand, younger clusters are well fitted by extended, power-law profiles, such as the Moffat–EFF profile, formulated by \citet{elson1987} with the goal of fitting the SBPs~mag~arcsec$^{-2}$ of young clusters in the Large Magellanic Cloud. Another relevant profile is that introduced by \citet{Wilson1975}, which is based, like King models, on an isothermal sphere, but with a more extended halo. Wilson profiles were originally developed to fit the profiles of elliptical galaxies, but can also accurately reproduce the profiles of GCs \citep{mclaughlin2005}.

\begin{center}            
\begin{table}
\renewcommand{\arraystretch}{1.3}
    \setlength\tabcolsep{8.0pt}
    \begin{scriptsize}
	\caption{{\sc nProFit} fitting values. }
	\label{tabla:rh_muestra}
	\begin{tabular}{l r r r r r r} 
\hline 
Name     &  Model &  $c$/$\gamma$ & r$_{h}$ & R$_{gal}$$\dagger$ & FWHM$\dagger$ \\  
       &        &          & [pc]    & [kpc]    & [pixel]   \\  
 (1)   &  (2)   &  (3)     & (4)     & (5)      & (6)     \\  
\hline 
GC7  &   Wilson   &   1.60   &  3.79$\;^{0.06}_{1.36}$  &  6.04  &   9.15    \\  
GC16  &   King   &   2.01   &  12.24$\;^{0.02}_{0.7}$  &  16.61  &   4.27    \\  
GC30  &   King   &   1.83   &  12.90$\;^{0.02}_{0.51}$  &  5.94  &   4.62    \\  
GC43  &   Moffat   &   2.50   &  2.63$\;^{0.09}_{0.7}$  &  10.35  &   3.59    \\  
GC45  &   King   &   1.54   &  8.67$\;^{0.02}_{0.48}$  &  4.92  &   4.03    \\  
GC46  &   Moffat   &   2.50   &  21.26$\;^{0.03}_{2.63}$  &  5.93  &   3.96    \\  
GC55  &   King   &   1.54   &  10.17$\;^{0.02}_{0.48}$  &  11.27  &   5.02    \\  
GC58  &   Moffat   &   2.50   &  21.26$\;^{0.2}_{7.32}$  &  2.43  &   3.43    \\  
GC59  &   Moffat   &   8.70   &  0.62$\;^{0.0}_{0.05}$  &  11.09  &   5.97    \\  
GC60  &   King   &   2.39   &  14.09$\;^{0.04}_{0.52}$  &  18.27  &   3.75    \\  
GC75  &   King   &   2.33   &  14.18$\;^{0.01}_{0.19}$  &  11.65  &   3.89    \\  
GC108  &   Wilson   &   2.79   &  10.42$\;^{0.01}_{0.44}$  &  8.95  &   4.22    \\  
GC124  &   King   &   1.95   &  13.41$\;^{0.02}_{0.22}$  &  11.27  &   4.06    \\  
GC127  &   Moffat   &   2.50   &  3.56$\;^{0.02}_{1.63}$  &  12.12  &   3.38    \\  
GC143  &   King   &   1.75   &  8.91$\;^{0.02}_{0.25}$  &  12.23  &   4.36    \\  
\hline 
\hline 
FF     &  Model &  $c$/$\gamma$ & r$_{h}$ & R$_{gal}$$\dagger$ & FWHM$\dagger$ \\  
\hline 
FF95  &   King   &   1.02   &  7.34$\;^{0.04}_{0.95}$ &  2.46  &   6.53    \\  
FF107  &   King   &   1.54   &  12.38$\;^{0.02}_{0.39}$ &  11.79  &   3.38    \\  
FF159  &   Wilson   &   2.71   &  10.19$\;^{0.01}_{0.29}$ &  3.97  &   6.17    \\  
FF160  &   King   &   2.22   &  14.43$\;^{0.02}_{0.19}$ &  3.86  &   6.69    \\  
FF161  &   Moffat   &   2.50   &  9.88$\;^{0.1}_{1.65}$ &  2.20  &   4.24    \\  
FF163  &   King   &   1.70  &  7.40$\;^{0.02}_{0.26}$ &  2.25  &   5.55    \\  
FF173  &   King   &   1.54   &  10.29$\;^{0.02}_{0.44}$ &  6.25  &   2.76    \\  
FF174  &   King   &   2.01   &  13.19$\;^{0.02}_{0.2}$ &  2.23  &   6.21    \\  
FF176  &   King   &   1.62   &  7.40$\;^{0.02}_{0.3}$ &  3.69  &   6.10    \\  
FF177  &   King   &   1.13   &  8.34$\;^{0.04}_{0.74}$ &  5.07  &   5.31    \\  
FF179  &   King   &   1.54   &  7.25$\;^{0.02}_{0.34}$ &  15.13  &   6.12    \\  
FF181  &   King   &   1.20   &  9.04$\;^{0.03}_{0.94}$ &  15.85  &   8.11    \\  
FF187  &   King   &   1.54   &  7.49$\;^{0.02}_{0.34}$ &  5.89  &   6.19    \\  
FF188  &   King   &   1.68   &  9.64$\;^{0.02}_{0.27}$ &  4.51  &   6.20    \\  
FF189  &   Moffat   &   2.50   &  8.64$\;^{1.85}_{1.98}$ &  7.51  &   5.79    \\  
FF190  &   King   &   2.14   &  12.84$\;^{0.02}_{0.19}$ &  10.63  &   5.66    \\  
FF199  &   King   &   1.22   &  7.47$\;^{0.03}_{0.63}$ &  18.40  &   5.08    \\  
FF201  &   King   &   1.40   &  12.49$\;^{0.03}_{0.76}$ &  2.47  &   4.50    \\  
FF202  &   King   &   1.54   &  9.34$\;^{0.02}_{0.45}$ &  4.25  &   6.09    \\  
FF203  &   King   &   1.62   &  7.93$\;^{0.02}_{0.3}$ &  6.16  &   5.50    \\  
FF204  &   King   &   1.16   &  8.64$\;^{0.03}_{1.09}$ &  10.05  &   6.19    \\  
FF205  &   Wilson   &   2.71   &  10.21$\;^{0.01}_{1.22}$ &  2.86  &   6.10    \\  
FF206  &   King   &   1.32   &  10.90$\;^{0.03}_{0.77}$ &  5.61  &   5.19    \\  
FF210  &   Moffat   &   2.50   &  11.70$\;^{0.13}_{1.25}$ &  6.19  &   6.38    \\  
FF211  &   King   &   1.73   &  10.98$\;^{0.02}_{0.34}$ &  14.08  &   6.30    \\  
FF212  &   King   &   2.41   &  14.82$\;^{0.01}_{0.19}$ &  3.80  &   5.42    \\  
FF213  &   King   &   1.54   &  9.49$\;^{0.02}_{0.34}$ &  13.89  &   6.74    \\  
FF216  &   King   &   1.40   &  12.33$\;^{0.03}_{0.69}$ &  6.58  &   4.12    \\  
FF219  &   Moffat   &   2.50   &  13.09$\;^{0.18}_{1.62}$ &  5.53  &   6.45    \\  
\hline
       \end{tabular}
           \begin{tablenotes}
                \begin{small}
                \item {\it Columns:} 
                (1) GC name; 
                (2) best fitted model;
                (3) for King and Wilson models, the concentration, $c=log10(rt/rc)$,
                while for Moffat models the free parameter $\gamma$ controls the slope of the outer profile;
                (4) r$_{h}$ is the half-light radii;
                (5,6) galactocentric radii (R$_{gal}$$^\dagger$) and FWHM$^\dagger$.
                Values followed by a  $^\dagger$ are taken from L22.
                \end{small}
           \end{tablenotes}
        \end{scriptsize}
\end{table}
\end{center}

Given the broad range of ages explored in this work (1–13 Gyr), we fit Moffat–EFF, Wilson, and King profiles to the observed SBPs~mag~arcsec$^{-2}$ of the cluster sample. To extract the observed profiles and fit the models, we use the publicly available tool {\sc nProFit}.
{\sc nProFit} is a multipurpose tool that fits dynamical models to observed SBPs~mag~arcsec$^{-2}$. In order to extract the profiles, the local background is first subtracted from trimmed cutouts centred on the coordinates of each object of interest. Next, {\sc nProFit} extracts azimuthally averaged profiles through isophotal fitting.
In a subsequent iteration of the isophotal fitting, {\sc nProFit} computes the best-fitting ellipticities and position angles of the objects, which are then used in a final isophotal fitting.
In order to take instrumental effects into account in the model fitting, we obtain the point-spread function (PSF) of the {\sl HST} images. For this purpose, we first run {\sc SExtractor} \citep{Sextractor:1996} and subsequently {\sc PSFex} \citep{Psfex:2011} on the full image. Finally, we use {\sc nProFit} to fit PSF-convolved dynamical models to the extracted SBPs~mag~arcsec$^{-2}$, and hence obtain the structural parameters of the sources in the sample.

In Fig.~\ref{fig:nprofit_example}, we illustrate the results of the fitting procedure for the object GC55. We note that all three models provide good fits, with the King and Wilson models, in particular, yielding similar results, with $\Delta \chi^2 = 0.83$ and 0.86 respectively.
We bear in mind that, given the resolution of the {\sl HST} ACS (0\farcs05 pixel$^{-1}$) and the distance of NGC~4258, we obtain a physical scale of 1.8~pc~pixel$^{-1}$, which hinders the accurate determination of core radii for the clusters. 
Hence, at this distance, only a limited number of structural parameters can be robustly derived, including the half-light radii ($r_{\mathrm{h}}$), listed in column (4) of Table~\ref{tabla:rh_muestra}.

We note that in the majority of cases, King models provide better fits based on $\chi^{2}$ minimization, suggesting that most objects are dynamically evolved.
A small fraction of objects well fitted with Moffat–EFF profiles display halos without tidal truncation, which suggests the structure of younger objects. 
We also note that \fwhm\ and $r_h$ do not correlate directly. The value of $r_h$ depends on the fitted parameters, which reflect the shape and size of each model, and is determined by a combination of the cluster concentration and the extent of its halo. In addition, distance uncertainties introduce further differences between \fwhm\ and $r_h$.

\subsubsection{Size distribution}
\label{sec:size_distribution}

\begin{figure}
    \includegraphics[width=0.85\columnwidth]{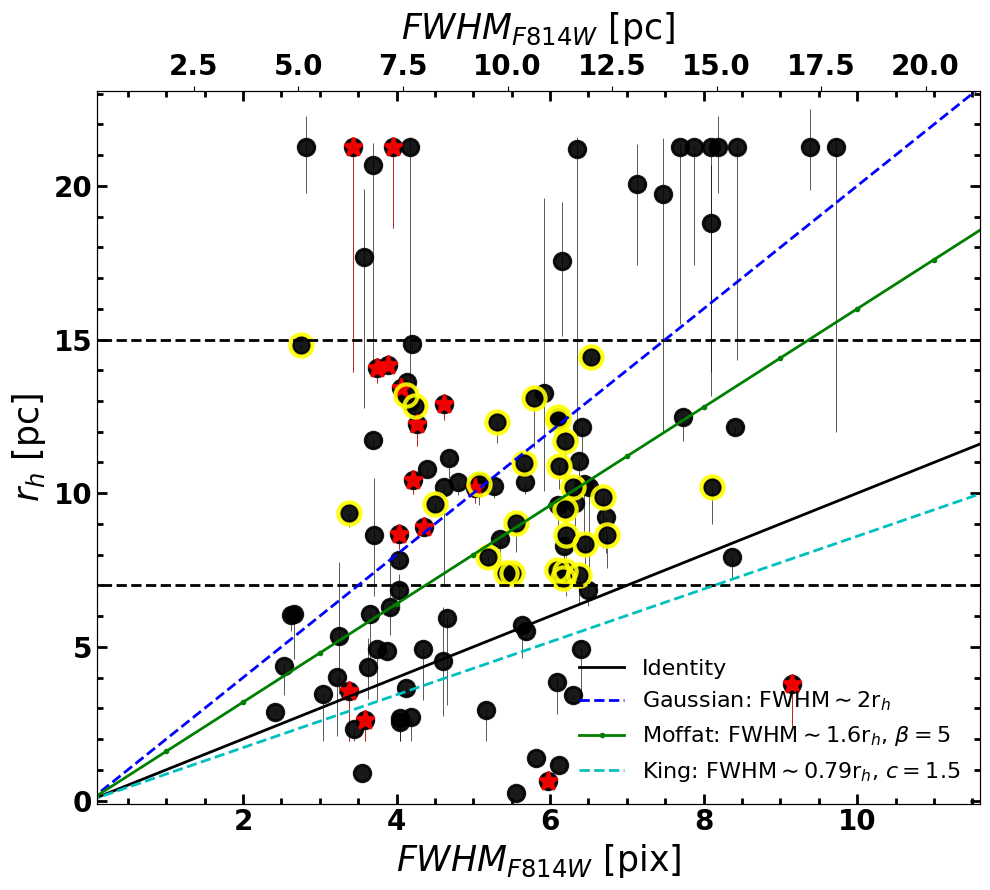}
    \includegraphics[width=0.85\columnwidth]{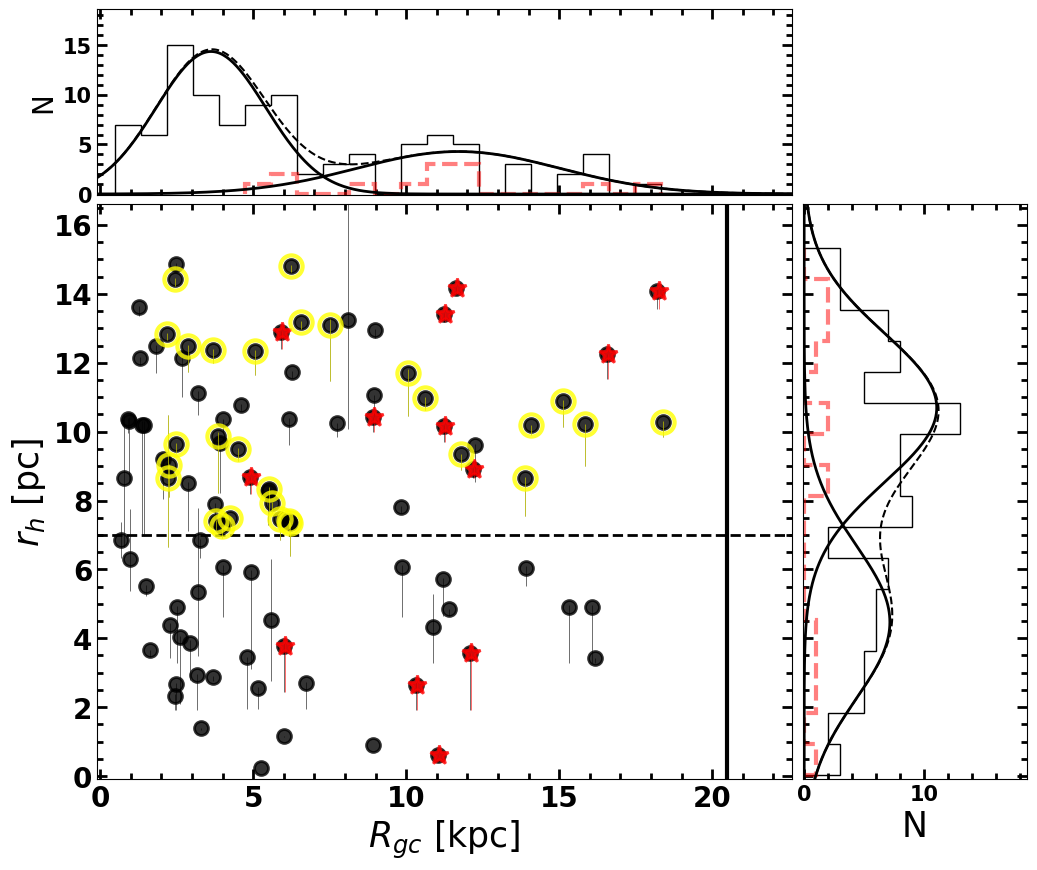}
    \caption{In both panels, 
    GC effective radii for the L22 photometric sample ({\it black dots}), spectroscopic sample ({\it red stars}), and FF candidates ({\it black dots encircled in yellow}).   
    {\it Top panel:} effective radius ($r_{h}$) {\it versus} FWHM in the F814W-band.
    lines show relations for Gaussian ({\it dashed blue}), Moffat with $\beta = 5$ ({\it solid green}), and King with $c = 1.5$ ({\it dashed cyan}) profiles; the solid black line indicates the identity.
    {\it Bottom panel:} $r_{h}$ {\it versus} projected Galactocentric distance ($R_{\rm gc}$);
    the dashed horizontal line marks 7\,pc, the vertical line $R_{25} = 20.5$\,kpc. Objects with $r_{\mathrm{h}} > 15$\,pc are excluded. Marginal panels show histograms of $r_{\mathrm{h}}$ and $R_{\mathrm{gc}}$; GMM components (solid lines) and sums (dashed lines) are shown (Table~4). Red dashed histograms correspond to the spectroscopic sample.  
    }      
    \label{fig:rh_distribution}
\end{figure}

The derived $r_{h}$ values of the GC candidates are shown in Fig.~\ref{fig:rh_distribution}. {\it Black circles} correspond to the photometric sample from L22, while {\it red stars} indicate the spectroscopic sample.
The top panel shows $r_{h}$ versus \fwhm\ in the F814W-band\footnote{The selection of clusters (both young and old) in L22 was performed using the \fwhm\ as one of the main criteria.}. The relations for different profiles are indicated: Gaussian ({\it dashed blue line}), Moffat with $\beta = 5$ ({\it solid green line}), and King with $c = 1.5$ ({\it dashed cyan line}). The solid black line represents the identity relation.
The $r_h$ distribution shows three distinct subgroups: below 7~pc, between 7 and 15~pc, and above 15~pc. Most objects with $r_h > 15$~pc exhibit large uncertainties; visual inspection indicates that they are often located near image edges or correspond to blended sources. Therefore, their measurements are considered unreliable, and only clusters with $r_h < 15$~pc are included in the subsequent analysis.

\begin{table*}
\begin{center}
    \setlength\tabcolsep{4.8pt}
   \caption{Statistical results from GMM.}
	\label{tabla:bimodalidad}
	\begin{tabular}{l c c c c c c c c c c c c c l c} 
\hline
Sample   & Peak1 &  $\sigma1$&   Peak2 & $\sigma2$&   \ngc$\dagger$ & $f_{2}$ &    D &  \multicolumn{3}{c}{$p$-values}  &  Kurtosis &   Bi \\  
(1)&        (2)  &   (3)  &   (4)   &      (5) &    (6)&     (7)&   (8) &  \multicolumn{3}{c}{(9)} &   (10)  & (11) \\ 
\hline
$r_{h}$ & 4.46$\pm$1.25 & 2.23$\pm$0.60 & 10.69$\pm$0.95 & 2.16$\pm$0.50 & 100 & 0.60$\pm$0.15 & 3.02$\pm$0.42 & 0.009 & 0.190 &  0.004 &  -0.917 & Y? \\  
\hline
$r_{gc}$ & 3.62$\pm$0.40 & 1.79$\pm$0.23 & 11.70$\pm$1.20 & 3.30$\pm$0.50 & 100 & 0.35$\pm$0.10 & 2.72$\pm$0.59 & 0.001 & 0.294 & 0.334 &  -0.295 & Y? \\ 
\hline
	\end{tabular}
           \begin{tablenotes}
                \begin{small}
    \item {\it Notes:} (1) Galaxy. 
    (2-3) Mean and standard deviation of the first peak in the double-Gaussian model. 
    (4-5) Mean and $\sigma$ of the second peak in the double-Gaussian model. 
    (6) Total number of GCs. 
    (7) Fraction of GCs associated with the second peak. 
    (8) Separation of the means, relative to their widths. 
    (9) GMM $p$-values based on the likelihood-ratio test $p$($\chi^{2}$): 
    peak separation $p$(DD), and 
    kurtosis $p$(kurt). Lower $p$-values are more significant.
    (10) Kurtosis of the distributions. 
    (11) Final bimodality assessment (yes, Y, or no, N).
    $\dagger$ Total number of GC candidates from L22.
                \end{small}
            \end{tablenotes}
\end{center}
\end{table*}

The bottom panel shows $r_{h}$ versus projected galactocentric distance ($R_{\rm gc}$); the marginal subpanels display the distributions of $r_{h}$ (right) and $R_{\rm gc}$ (top). The dashed horizontal black line at 7~pc separates compact and extended clusters, while the solid vertical black line marks $R_{25} \simeq 20.5$~kpc (the radius at the B-band 25~mag~arcsec$^{-2}$ isophote, \citealt{RC3}). In both histogram subpanels, possible bimodal distributions are tested using GMM, with the results presented in Table~\ref{tabla:bimodalidad}.
For a distribution to be considered bimodal, the kurtosis must be negative, the separation $D > 2$, and the $p$-values must be small. 
For $r_{h}$ and $R_{\rm gc}$, we find kurtosis of $-0.92$ and $-0.29$, separations of $D = 3.02 \pm 0.42$ and $2.72 \pm 0.59$, and corresponding $p(\chi^2)$ values of 0.009 and 0.001, respectively.

In Fig.~\ref{fig:rh_distribution}, a significant population of very extended clusters is observed ({\it solid black circles surrounded in yellow}), with effective radii larger than 7~pc. These clusters are found at all galactocentric distances, from the central regions to the outskirts of the galaxy. A subset of the extended clusters (with sizes between 7 and 12~pc), located at small galactocentric distances ($< 5$~kpc), shows large errors on $r_{h}$, which may be attributed to issues with the background estimation.

Extended clusters classified as faint fuzzy clusters (FFs) have been previously studied by several authors \citep{Hwang:2006, Mayya:2013, Simanton:2015, Miguel:2025}. According to their classical definition \citep{LarsenBro:2000, Peng:2006}, FFs are red, with colours ($(V-I) > 1$~mag) comparable to those of metal-rich GCs; however, they are distinguishable by their diffuse appearance, fainter magnitudes ($M_{V} > -7$~mag), and larger effective radii ($r_{h} > 7$~pc).
Their unique structural properties suggest their formation channels are different from those of more compact GCs. In the photometric sample of L22, 37 objects satisfy the colour, magnitude, and $r_{h}$ criteria to be considered FF candidates. After visual inspection, at least seven of the FF candidates appear to be pairs of closely spaced objects. Therefore, the number of genuine FF candidates is reduced to 30. On the other hand, none of the objects in the spectroscopic sample fall within this category. 

\subsection{Metallicity, Age and Extinction}
\label{seccion:hbeta_mgfe}
         
\begin{center}            
\begin{table*}
    \setlength\tabcolsep{5.8pt}
	\centering 
        \begin{scriptsize} 
	\caption{Measured metallicities and indices.} 
	\label{tabla:indices_medidos}
	\begin{tabular}{l r r r r r r r r r r} 
    \hline  
GC    &        [Fe/H]&    Fe52&   Fe53&   Fe54  & & H$\beta$$^{\dagger}$ \\ 
      &        [dex] &   [mag]&  [mag]& [mag]   & & [\AA]  \\ %
(1)   &         (2)&     (3)&   (4)&      (5)   &  & (6)    \\
\hline
GC7   &     $-$0.791$\pm$0.432   &  $-$0.013$\pm$0.010  &     0.047$\pm$0.010  &  $-$0.041$\pm$0.020   & &    2.680$\pm$0.026    \\   
GC15  &       ...     &  $-$0.006$\pm$0.010  &  $-$0.009$\pm$0.010  &     0.006$\pm$0.010   & &    2.580$\pm$0.023               \\   
GC16  &     $-$1.153$\pm$0.245   &     0.041$\pm$0.010  &     0.030$\pm$0.010  &     0.032$\pm$0.010   & &   3.050$\pm$0.023     \\   
GC20  &     $-$1.394$\pm$0.305   &     0.016$\pm$0.010  &     0.034$\pm$0.010  &     0.014$\pm$0.010   & &   3.130$\pm$0.013     \\   
GC22  &     $-$1.021$\pm$0.420    &     0.038$\pm$0.010  &     0.057$\pm$0.010  &     0.015$\pm$0.010     & &   1.480$\pm$0.020   \\  
GC27  &     $-$1.233$\pm$0.407   &     0.049$\pm$0.010  &     0.018$\pm$0.010  &     0.023$\pm$0.010     & &   2.220$\pm$0.013    \\  
GC30  &     $-$0.882$\pm$0.254   &     0.050$\pm$0.010  &     0.055$\pm$0.010  &     0.028$\pm$0.010     & &   2.930$\pm$0.015    \\  
GC43  &      0.124$\pm$0.209   &     0.051$\pm$0.010  &  $-$0.008$\pm$0.010  &     0.129$\pm$0.010   & &   1.860$\pm$0.021        \\  
GC45  &     $-$0.887$\pm$0.575   &  $-$0.021$\pm$0.010  &     0.043$\pm$0.010  &  $-$0.028$\pm$0.020     & &    0.410$\pm$0.021   \\  
GC46  &     $-$1.180$\pm$1.017    &  $-$0.006$\pm$0.020  &     0.033$\pm$0.020  &     0.027$\pm$0.030     & &    3.770$\pm$0.032  \\  
GC53  &     $-$1.636$\pm$0.462   &     0.022$\pm$0.010  &     0.021$\pm$0.010  &  $-$0.008$\pm$0.010     & &    0.230$\pm$0.022   \\  
GC55  &     $-$1.358$\pm$0.527   &     0.010$\pm$0.010  &     0.036$\pm$0.010  &     0.007$\pm$0.010     & &   2.990$\pm$0.010    \\  
GC58  &     $-$2.024$\pm$0.716   &  $-$0.005$\pm$0.010  &     0.009$\pm$0.010  &     0.005$\pm$0.010     & &    1.400$\pm$0.022   \\  
GC59  &     $-$0.738$\pm$0.662   &     0.064$\pm$0.010  &     0.026$\pm$0.010  &     0.019$\pm$0.010     & &   2.110$\pm$0.015    \\  
GC60  &     $-$1.144$\pm$0.500     &     0.038$\pm$0.010  &     0.021$\pm$0.010  &     0.041$\pm$0.010     & &   3.020$\pm$0.016   \\ 
GC65  &      ...       &   $-$0.006$\pm$0.010  &  $-$0.021$\pm$0.010  &  $-$0.096$\pm$0.010   & & 2.110$\pm$0.020                  \\ 
GC75  &     $-$0.062$\pm$0.334   &     0.104$\pm$0.010  &     0.088$\pm$0.010  &     0.072$\pm$0.010     & &   0.720$\pm$0.009     \\ 
GC100 &      $-$1.292$\pm$0.762  &     0.026$\pm$0.020  &  $-$0.036$\pm$0.020  &     0.030$\pm$0.020     & &    1.410$\pm$0.017    \\ 
GC108 &      $-$1.584$\pm$0.803  &     0.038$\pm$0.020  &     0.022$\pm$0.020  &     0.005$\pm$0.010     & &   1.630$\pm$0.030     \\ 
GC124 &      $-$0.008$\pm$0.488  &  $-$0.028$\pm$0.020  &     0.084$\pm$0.020  &    -0.041$\pm$0.030   & &    2.540$\pm$0.016      \\ 
GC127 &      $-$1.044$\pm$0.727  &     0.038$\pm$0.020  &     0.041$\pm$0.020  &     0.034$\pm$0.020     & &   4.000$\pm$0.015     \\ 
GC227 &      $-$0.261$\pm$0.471  &     0.105$\pm$0.020  &     0.087$\pm$0.020  &     0.038$\pm$0.010     & &   2.180$\pm$0.017     \\ 
GC231 &      $-$0.599$\pm$0.430   &     0.046$\pm$0.010  &     0.089$\pm$0.010  &     0.061$\pm$0.010     & &   1.950$\pm$0.022    \\ 
GC232 &      $-$0.967$\pm$0.282  &     0.046$\pm$0.010  &     0.040$\pm$0.010  &     0.040$\pm$0.010     & &   2.140$\pm$0.014     \\ 
GC233 &      $-$1.692$\pm$0.970   &     0.012$\pm$0.010  &     0.024$\pm$0.010  &  $-$0.002$\pm$0.010     & &    2.890$\pm$0.010   \\ 
GC237 &      $-$0.939$\pm$0.371  &     0.059$\pm$0.010  &     0.042$\pm$0.010  &     0.011$\pm$0.010     & &   1.710$\pm$0.013     \\ 
GC244 &      $-$1.091$\pm$0.346  &     0.038$\pm$0.010  &     0.009$\pm$0.010  &     0.043$\pm$0.010     & &   2.380$\pm$0.014     \\ 
GC255 &      $-$0.986$\pm$0.646  &     0.050$\pm$0.010  &    -0.051$\pm$0.010  &     0.024$\pm$0.020     & &    0.940$\pm$0.007    \\ 
GC258 &      $-$0.961$\pm$0.724  &     0.055$\pm$0.010  &     0.039$\pm$0.010  &     0.019$\pm$0.020     & &   2.370$\pm$0.017     \\ 
GC260 &      $-$1.011$\pm$0.440   &     0.041$\pm$0.010  &     0.055$\pm$0.010  &     0.016$\pm$0.010     & &   3.410$\pm$0.015    \\ 
GC262 &      $-$0.897$\pm$2.440   &  $-$0.002$\pm$0.020  &     0.046$\pm$0.020  &     0.036$\pm$0.010     & &    3.510$\pm$0.018   \\ 
GC265 &      $-$0.104$\pm$1.581  &  $-$0.027$\pm$0.020  &     0.008$\pm$0.020  &     0.091$\pm$0.030     & &    0.540$\pm$0.042    \\ 

\hline   
        \end{tabular}
           \begin{tablenotes}
                \begin{small}
                \item 
                {\it Columns:} 
                (1) GC name; 
                (2) [Fe/H] measured;
                (3, 4, 5) Fe52 Fe53 and Fe54 estimated using eq. 2 from \citet{BrodieHuchra1990}; 
                (6) H${\beta}^{\dagger}$, 
                estimated using eq. 2 from \citet{Trager:1998}.
                \end{small}
           \end{tablenotes}
        \end{scriptsize}
\end{table*}
\end{center}

\subsubsection{Metallicity from Fe Lick indices}
\label{seccion:medidicon_metalicidad}

In this work, metallicity is defined as the iron abundance ratio [Fe/H], unless otherwise stated. We use the bandpass definitions of three Fe Lick indices (Fe52, Fe53, and Fe54) \citep{Burstein:1984} to characterize the iron absorption features in the spectra of the GC candidates in our sample. These definitions specify the feature and pseudo-continuum bandpasses used to measure each index. We measure the indices directly from the observed spectra, without transforming them onto the original Lick/IDS system using Lick standard stars.
To ensure a consistent comparison with the SSP models, whose spectra have a higher spectral resolution than our observations, we degraded the model spectra to match the spectral resolution and wavelength sampling of the observed spectra before measuring the indices, as described in Section 3.2 of L24.
For the spectra obtained with GTC/OSIRIS (R1000B), the spectral indices were computed using eq.~2\footnote{
$ I = -2.5\log_{10}\left[2\int_{\lambda_{1}}^{\lambda_{2}}\frac{F_{\rm I}}{F_{\rm BC}+F_{\rm RC}},d\lambda\right]$,
\noindent where $F_{\rm I}$ is the mean flux measured in the central bandpass of the index, and $F_{\rm BC}$ and $F_{\rm RC}$ are the mean fluxes measured in the continuum bandpasses on the blue and red sides of the index.} from \citet{BrodieHuchra1990}. The uncertainties for each index were estimated using 1000 Monte Carlo simulations, following the index definitions and incorporating the flux uncertainties into the simulations. The measured spectral indices and their associated uncertainties are reported in columns (3–5) of Table~\ref{tabla:indices_medidos}.

\begin{figure} 
    \includegraphics[width=1.\columnwidth]{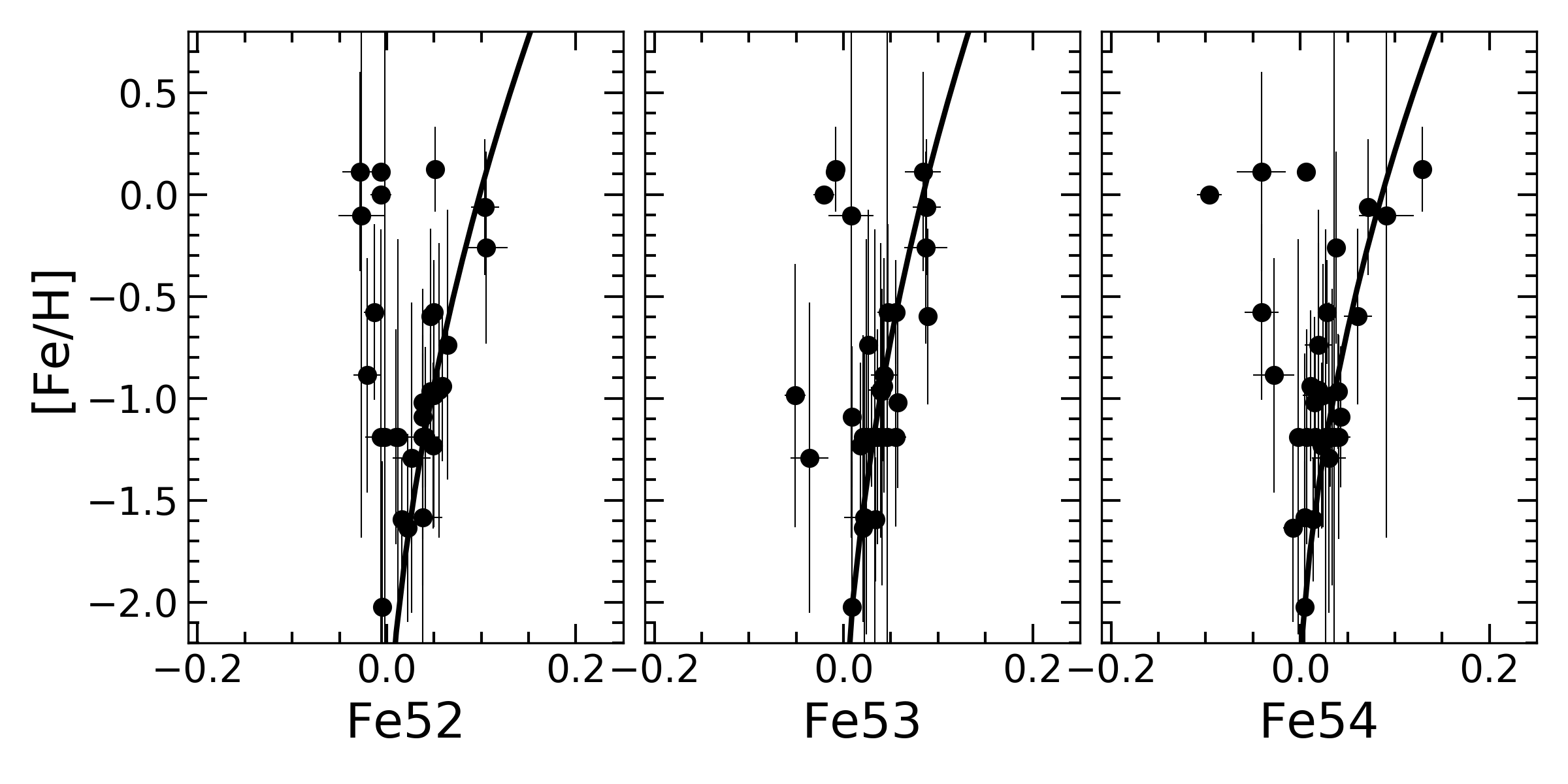}     
    \caption{\meta\ {\it versus} iron indices. Each {\it solid black circle} represents a GC candidate.
    The {\it solid black lines} represent the curves defined by eq.\ 4 in L24.    
    }
    \label{figura:indices_medidos} 
\end{figure}

To infer the chemical abundances of the GC candidates, we use empirical relations between metallicity and the three iron indices Fe52, Fe53, and Fe54, originally proposed by \citet{Mayya:2013} and later applied by L24, \citet{Ovando:2024}, and S25. The behaviour of each spectral index as a function of metallicity is well described by a second-order equation (eq.~4\footnote{
$([{\rm Fe}/{\rm H}]-{\rm k})^{2} = 4{\rm p}({\rm index}-{\rm h})$,
\noindent where $k$, $p$, and $h$ are empirically derived coefficients.} in L24). The individual fits for Fe52, Fe53, and Fe54 are shown in Figure~\ref{figura:indices_medidos}. The metallicity values listed in column (2) of Table~\ref{tabla:indices_medidos} correspond to the weighted mean derived from the three iron indices. The uncertainty in [Fe/H], also listed in Table~\ref{tabla:indices_medidos}, was calculated by propagating the errors of the Fe indices and the uncertainties in the polynomial coefficients. The \meta\ values are plotted against the spectral iron indices (Fe52, Fe53, and Fe54) in Fig.~\ref{figura:indices_medidos} (black dots).
Although full spectral fitting techniques \citep[e.g. pPXF;][]{Cappellari:2004} constitute a powerful modern approach, their results may still be influenced by the age–metallicity degeneracy, which becomes more severe for old stellar populations \citep[][]{Worthey:1994}. To mitigate this effect, we adopt a two-step procedure: metallicity is first derived from age-insensitive Lick indices, and the age is subsequently estimated at fixed metallicity. This methodology yields more robust and physically consistent results for systems in the old-age regime. Below, we present a summary of the age estimation with {\sc IspecFit} (L24).

\subsubsection{Spectral fit: age and extinction determination}
\label{seccion:spectral_fit}

L24 present the method for age and extinction determination using {\sc IspecFit}; an updated version
is presented in S25. A brief summary of the method is given below. The age for each GC candidate is estimated by matching the observed spectrum with an
SSP model spectrum from the updated version of the \citet{Bruzual:2003} models \citep[see][for details]{Plat:2019, Mayya:2023}. These models are based on the MILES \citep[][]{Miles:2006} library, synthesized for the Kroupa \citep[][]{Kroupa:2003} initial mass function, at six metallicities $Z =$ 0.0001, 0.0004, 0.004, 0.008, 0.02, 0.05, and ages from 1 to 13.75~Gyr.
The fitting is carried out by minimizing $\chi^2$ over windows of $\Delta\lambda\sim300$~\AA.
For a spectral window $k$, we calculate a reduced $\chi_k^2$.\footnote{
$\chi^{2}_{k} = \frac{1}{\nu} \sum_{i=1}^{n_k}\left(\frac{{\rm F}_{{\rm obs},k}(\lambda_i) - {\rm F}_{{\rm mod},k}(\lambda_i) }{\sigma_{{\rm obs},k}}\right)^{2}$, 
where $k$ denotes the spectral window, $n_k$ is the number of spectral
points with well-measured fluxes, ${\rm F}_{{\rm obs},k}$ is the observed
spectrum, ${\rm F}_{{\rm mod},k}$ is the model spectrum,
$\sigma_{{\rm obs},k}$ is the standard deviation of the flux, and
$\nu=n_k-1$ is the number of degrees of freedom \citep{Wall:2012}.
}
For a given GC and SSP model, the final $\chi^2$ over the entire spectral range is calculated as the average of the $\chi_k^2$ values over all spectral windows.
This process is repeated for all SSP ages between 1 and 13.75~Gyr, and the model age with the minimum $\chi^{2}$ is taken as the best age estimate for the GC candidate.

{\sc IspecFit} estimates extinction in narrow lambda ranges ($\sim$300~\AA). The extinction differences between distinct $n_k$ points within each 300~\AA\ window are ignored in a first approximation.
However, the extinction correction is calculated in an iterative way. 
Extinction ($A_{V}$) is estimated with eq.\ 7 in L24,\footnote{
    $A_{V}=\frac{\log (F_{\rm obs})- \log (F_{\rm mod})}{-0.4\cdot[E_{\rm MW}(\lambda)-1]}$, where $F_{\rm obs}$, $F_{\rm obs}$, and $F_{\rm mod}$ are the average flux values over windows $\sim$300~\AA\ width,  centered at $\lambda$, in the blue and red parts of the spectra, measured in the observed and best-fit model spectra, respectively; $E_{\rm MW}$ is the Milky Way extinction curve from \citet{Cardelli:1989}. 
  } 
using the MW extinction curve from \citet{Cardelli:1989} to deredden the spectra.
All model spectra are reddened using the initially determined $A_{V}$, and normalized to the observed flux at $\lambda_{V}$; the entire fitting procedure is repeated until 
the age and $A_{V}$ values converge. In general, the solution converges after two or five iterations, for high and low S/N spectra, respectively.
The ages and extinctions derived from the best-fitting models are listed in Table~\ref{tabla:resultados}, columns~(3) and~(4), respectively.
According to $\chi^2$ statistics, all models that satisfy
$\nu(\chi^{2}-\chi^{2}_{\rm min})=1$ are statistically consistent with the
best-fitting model at the 68\% confidence level (for one free parameter;
see \citealt{Wall:2012}). We use this criterion to estimate the
uncertainties on the best-fit ages.

\begin{table} 
        \setlength\tabcolsep{5.5pt} 
	\centering  
         \begin{scriptsize}
	\caption{GC candidates spectral fit parameters: age, extinction, and $\chi^2$. } 
	\label{tabla:resultados} 
    \renewcommand{\arraystretch}{1.5}
	\begin{tabular}{l r r r r c  }  
	\hline 
GC    & [Fe/H]$_{\rm model}$ & Age  & A$_{v}$ &  $\chi^{2}$ \\ 
      &             & (Gyr)  &  (mag)   &     \\ 
(1)   &  (2)        &  (3)   &  (4)     &  (5) \\ 
	\hline 
GC7   &    $-$1.249    &      1.91$\;^{0.50}_{0.50}$      &     0.03$\pm$0.33  &    0.79 \\ 
GC15   &    $-$0.330    &      1.23$\;^{0.50}_{0.50}$      &     0.0$\pm$0.23  &    1.44 \\ 
GC16   &    $-$1.249    &      3.50$\;^{0.50}_{0.50}$      &     0.0$\pm$0.23  &    0.23 \\  
GC20   &    $-$1.647  &      12.57$\;^{0.50}_{0.50}$      &     2.0$\pm$0.16  &    0.22 \\ 
GC22   &    $-$1.249    &      11.66$\;^{3.25}_{1.0}$      &     0.84$\pm$0.35  &    0.4 \\    
GC27   &    $-$1.249    &      10.53$\;^{1.50}_{1.00}$      &     0.0$\pm$0.16  &    0.41 \\    
GC30   &    $-$1.249   &      10.07$\;^{0.50}_{0.50}$      &     0.0$\pm$0.15  &    0.44 \\  
GC43   &    0.096    &      1.00$\;^{0.50}_{0.50}$      &     0.08$\pm$0.24  &    0.48 \\    
GC45   &    $-$1.249    &      13.25$\;^{0.50}_{0.50}$      &     0.38$\pm$0.34  &    0.85 \\    
GC46   &    $-$1.249$^{\dagger}$    &      5.08$\;^{5.75}_{5.75}$      &     0.0$\pm$0.34  &    0.55 \\    
GC53   &    $-$1.647    &      12.12$\;^{0.50}_{0.50}$      &     1.0$\pm$0.27  &    0.89 \\    
GC55   &    $-$1.647    &      10.07$\;^{0.50}_{0.50}$      &     0.0$\pm$0.23  &    0.69 \\    
GC58   &    $-$1.647    &      12.12$\;^{0.50}_{0.50}$      &     0.0$\pm$0.18  &    0.76 \\    
GC59   &    $-$1.249    &      13.02$\;^{1.00}_{1.00}$      &     0.0$\pm$0.22  &    0.29 \\    
GC60   &    0.096   &      1.23$\;^{0.50}_{0.50}$      &     0.0$\pm$0.35  &    2.30 \\ 
GC65   &    $-$1.249    &      11.21$\;^{0.50}_{0.50}$      &     1.0$\pm$0.27  &    1.39 \\    
GC75   &    $-$0.330    &      13.25$\;^{3.25}_{0.50}$      &     0.0$\pm$0.23  &    1.20 \\    
GC100   &    $-$1.647    &      12.12$\;^{0.25}_{3.00}$      &     0.0$\pm$0.26  &    1.79 \\    
GC108   &    $-$1.647    &      13.25$\;^{7.75}_{7.75}$      &     0.27$\pm$0.23  &    0.55 \\    
GC124   &    $-$0.33    &      1.23$\;^{0.50}_{0.50}$      &     0.0$\pm$0.24  &    ${\dots}$ \\  
GC127   &    $-$1.249    &      5.08$\;^{1.25}_{2.00}$      &     0.0$\pm$0.26  &    1.11 \\  
GC227   &    $-$0.330    &      8.03$\;^{0.50}_{0.50}$      &     0.0$\pm$0.16  &    0.71 \\    
GC231   &    $-$0.6392    &      12.12$\;^{0.50}_{0.50}$      &     0.0$\pm$0.22  &    0.62 \\    
GC232   &    $-$1.249   &      12.12$\;^{0.50}_{0.50}$      &     0.0$\pm$0.21  &    7.54 \\ 
GC233   &    $-$1.647    &      13.25$\;^{0.50}_{0.50}$      &     0.44$\pm$0.23  &    6.85 \\    
GC237   &    $-$1.249    &      13.25$\;^{0.50}_{0.50}$      &     0.0$\pm$0.29  &    0.23 \\    
GC244   &    $-$1.249    &      11.21$\;^{0.75}_{5.50}$      &     0.0$\pm$0.36  &    0.48 \\    
GC255   &    $-$1.249    &      13.25$\;^{0.50}_{0.50}$      &     0.0$\pm$0.51  &    0.40 \\    
GC258   &    $-$1.249    &      1.68$\;^{0.50}_{0.50}$      &     0.0$\pm$0.50  &    0.29 \\    
GC260   &    $-$1.249   &      1.23$\;^{0.50}_{0.50}$      &     0.0$\pm$0.48  &    0.25 \\ 
GC262   &    $-$1.249   &      10.98$\;^{0.50}_{0.50}$      &     1.0$\pm$0.48  &    0.61 \\ 
GC265   &    $-$0.330    &      12.12$\;^{0.50}_{0.50}$      &     1.0$\pm$0.48  &    2.58 \\        
\hline  
        \end{tabular}  
           \begin{tablenotes}  
            \begin{small}  
            \item {\it Columns:} 
            (1) GC candidate name; 
            (2) metallicity from models;
            (3) age from models and its error, determined from $\chi^{2}$;
            (4) visual extinction and its error. 
            (5) $\chi^{2}$ value.
            \end{small}  
           \end{tablenotes}                  
        \end{scriptsize}
\end{table}
\renewcommand{\arraystretch}{1}

\begin{figure} 
    \includegraphics[height=5.cm,width=8.5cm]{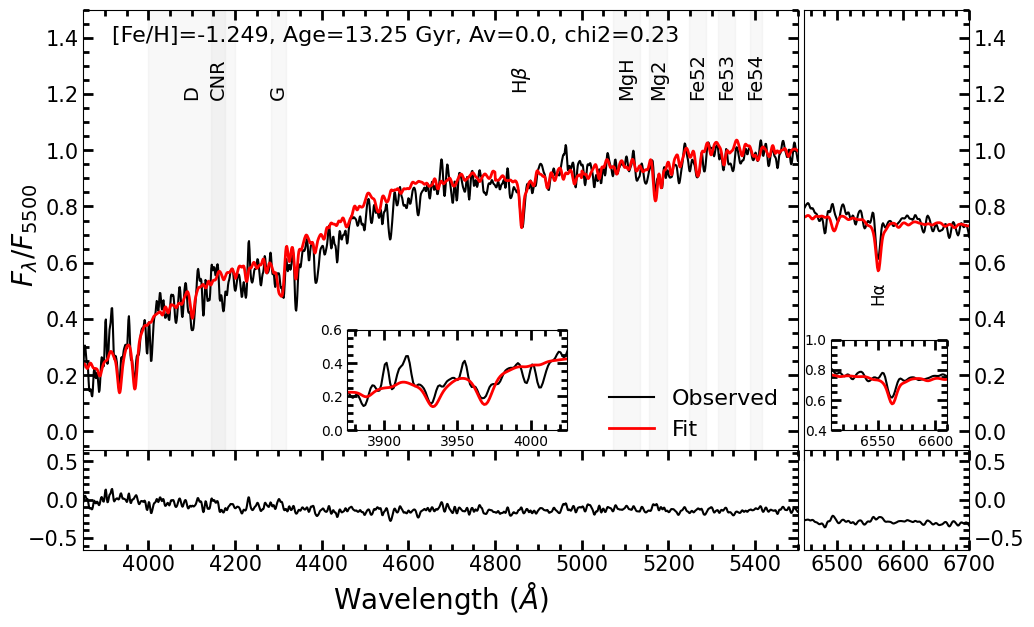}    
    \caption{
    Fit to observed spectrum ({\it black line}) with model SSP ({\it red line}) for GC237, an illustrative GC with moderate quality (SNR=19.5) spectrum.    
    Gray bands indicate the wavelength coverage of the spectral indices. The fitted parameters are: \meta$ = -1.249$, Age = 13.25~Gyr, $A_{V} = 0$~mag, and $\chi^2 = 0.23$.
    The bottom panels show the fit residuals. 
    Inset windows zoom into the regions around the CaH+K (left) and H$\alpha$ (right) lines.
    }
    \label{figura:espectro_observado_ajustado}
\end{figure}

In Figure~\ref{figura:espectro_observado_ajustado}, we show the fitted spectrum for one of the representative candidates, GC237. The metallicity derived from the Lick indices is \meta\ = $-0.939 \pm 0.371$; 
the closest model in the grid, with \meta$_\mathrm{model}$ = $-1.249$, yields a best-fit age of $13.25 \pm 0.5$~Gyr. 
The residuals are shown in the bottom panel. 
To illustrate the goodness of the fit, we zoom in on the Ca H+K region and the H$\alpha$ line. Notably, the best-fit SSP model, including the derived $A_V$, reproduces both the strength of the H$\alpha$ line and the continuum level remarkably well, in spite of the fact that the fitting was performed only blueward of $\sim$5600~\AA.

\subsubsection{Effect of possible presence of Blue Horizontal Branch Stars on the derived ages}
\label{seccion:blue_stars}

An old population with a blue or an extended horizontal branch (HB) can exhibit enhanced H$\beta$ absorption and mimic the spectral signatures of a younger population when analyzed with standard SSP models \citep{Maraston:2000, Schiavon:2004}. This age--HB degeneracy is particularly relevant for metal-poor GCs, for which HB morphology can vary substantially and is not determined by metallicity alone. Indeed, models that do not adequately account for extended HB populations can systematically underestimate the ages of old GCs from their integrated spectra \citep{Koleva:2008, Leath:2022}. This effect would be particularly relevant for the GCs having relatively high H$\beta$ equivalent widths, e.g. EW(H$\beta) > $2.5\,\AA. In order to investigate this possibility, we measured EW(H$\beta$) for all our clusters following the Lick/IDS index definitions of \citet{Trager:1998}. The resulting values are given in column (6) of Table~\ref{tabla:indices_medidos}. We find that 10 objects of our sample of 32 objects have EW(H$\beta) > $2.5\,\AA. Specifically, we want to investigate whether the clusters whose inferred age $<$10~Gyr could have been affected by the presence of BHBs. In order to do that we follow the test suggested by \citet[][]{Cabrera:2022}. Using the Galactic GCs with BHBs, they established that the presence of BHBs can be inferred from the integrated spectra of GCs by analyzing the residuals of the fit for Ca\,{\sc ii} H+H$\epsilon$ and K lines. An underestimation of the age results in model Ca\,{\sc ii} H+H$\epsilon$ stronger than that observed, whereas the reverse was true for the Ca\,{\sc ii} K line. The residual plots for all GCs that have EW(H$\beta) > $2.5\,\AA\  or inferred age $<$10 Gyr are presented as an appendix in Figure~\ref{fig:spectra_ca}. 
If genuinely metal-poor old clusters were assigned a younger age, the residuals in the Ca\,{\sc ii} H and K lines would be negative and positive, respectively, as illustrated in Figure 7 of \citet[][]{Cabrera:2022}. In none of the GCs, we find such residual patterns, suggesting that the observed spectra are not noticeably affected by the presence of the BHB stars. 

\section{Discussion}

We analysed spectra for 80 objects in this work, including those from G19. From this dataset, we selected a final sample of 34 star clusters with high-quality spectra, from which we derived physical parameters such as ages, metallicities, and recession velocities.
All 34 GC spectra are of sufficient quality to allow for reliable measurements of their recession velocities (see column (7) in Table~\ref{tabla:muestra}). These measurements serve as a basis for exploring the properties of the GC population and investigating their origin within a cosmological framework.

We next discuss the metallicity and age distributions of our sample (Sections~\ref{sec:metallicity-colour} and \ref{sec:age}). In Section~\ref{sec:distribucion_velocidad}, we examine the spatial and size distributions and compare the kinematic properties of our GCs with those expected for halo and disc populations. Finally, in Section~\ref{sec:age_metalicidad}, we interpret our results within a cosmological framework, combining our age and metallicity measurements with those from other samples analysed using similar methods.

\subsection{Metallicity}
\label{sec:metallicity-colour}

The metallicity distribution of GCs in the MW is widely recognized to be bimodal \citep[e.g.,][]{Zinn:1985, Bica:2006, Cezario:2013}. Similar bimodal distributions have also been reported for other galaxies such as M31 \citep[e.g.,][]{Ashman:1993, Barmby:2006, Fan:2008} and M81 \citep[e.g.,][]{Nantais:2010}.
However, more recent studies suggest that this bimodality is either weakly detected or absent altogether, as also observed in M31 \citep{Cezario:2013}, M81 \citep{Lomeli:2024}, and in the present case of NGC~4258. The lack of a pronounced blue (metal-poor) peak in the metallicity distributions of spiral galaxies can be explained by observational biases, particularly the under-representation of GCs populating the galactic halos, or it may simply reflect a genuinely unimodal metallicity distribution.

\begin{figure} 
    \includegraphics[width=0.90\columnwidth]{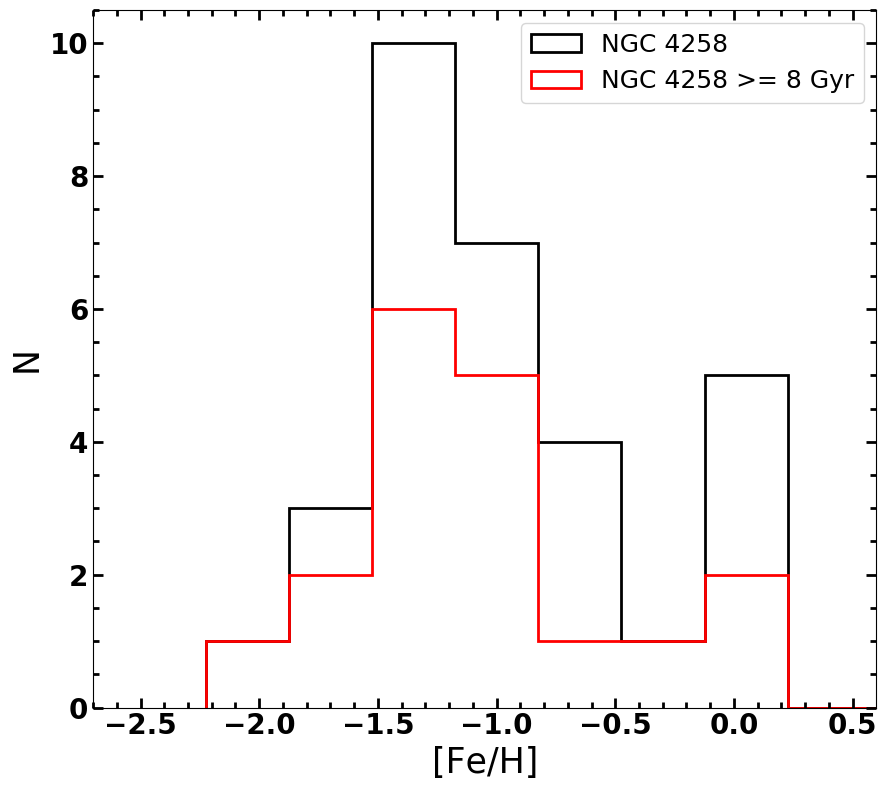}    
    \caption{GC metallicity distribution.
    {\it Solid black line:} NGC~4258, entire sample;
    {\it solid red line:} GCs in NGC~4258 with age $\geq$8~Gyr.
    }
    \label{figura:metalicidad} 
\end{figure}

Figure~\ref{figura:metalicidad} presents the metallicity distribution of all sample in NGC 4258 ({\it black solid line}), along with the subsample of clusters with ages $\geq$ 8~Gyr ({\it solid red line}). 
According to the Gaussian Mixture Modeling\footnote{GMM performs a robust statistical test for evaluating bimodality, and uses likelihood ratios to compare the goodness of the fit of a double-Gaussian versus a single-Gaussian model. This method is independent of the sample's binning.} \citep[GMM,][]{Muratov:2010} analysis, the full sample is best-fitted by a single-Gaussian model with mean $\mu = -0.88 \pm 0.10$~[dex] and FWHM $\sigma = 0.55 \pm 0.10$~[dex]  .
For the subsample of old clusters (age $\geq$ 8~Gyr), the unimodal Gaussian fit yields $\mu = -1.01 \pm 0.13$~[dex] and $\sigma = 0.50 \pm 0.10$~[dex], which represents a shift of 0.20~dex toward lower metallicities, compared to the full sample. Two possible interpretations arise: the shift lies within the uncertainty margins and may not be statistically significant. Alternatively, it could reflect the contribution of younger clusters, with systematically higher metallicities, to the full sample.
We also tested the sample for bimodality using the GMM method, but 
the resulting distribution has a low separation index and high $p$-value, i.e., it does not satisfy the statistical criteria to be considered robust, suggesting that a unimodal fit is more appropriate for this sample.
However, given the relatively small number of spectroscopically confirmed GCs and the uncertainties in [Fe/H], we regard the evidence for rejecting or confirming a bimodality as tentative.

When comparing our metallicity estimates with those of GC systems in other galaxies, we find that the metallicity range of our old sample (from [Fe/H]$\mathrm{min} = -2.02$ to [Fe/H]$\mathrm{max} = -0.06$) is consistent with the distributions in the MW \citep[{[Fe/H]$\mathrm{min} = -2.37$, [Fe/H]$\mathrm{max} = -0.10$;}][]{Harris:1996} and in M31 \citep[{[Fe/H]$\mathrm{min} = -2.2$, [Fe/H]$\mathrm{max} = -0.3$;}] [old clusters only]{Cezario:2013}.\footnote{G17 find that the mean optical and optical-near-infrared colours (in the CFHT filters) of the NGC~4258 cluster system are consistent with those
of the Milky Way and M~31, after extinction is taken into account.}
In contrast, the metallicity distribution compiled for M81 \citep[][]{Perelmuter_spec:1995, Nantais:2010, Lomeli:2024} spans a broader metallicity range( $-3.62 < \mathrm{[Fe/H]} < 1.45$), differing from those reported for the other systems.
However, further work is required to establish whether these discrepancies are genuine. 
In particular, the M81 sample should be filtered by age and carefully assessed for contamination, differences in metallicity determination methods, and the possible inclusion of young clusters and stellar associations.

\begin{figure}
    \includegraphics[width=0.9\columnwidth]{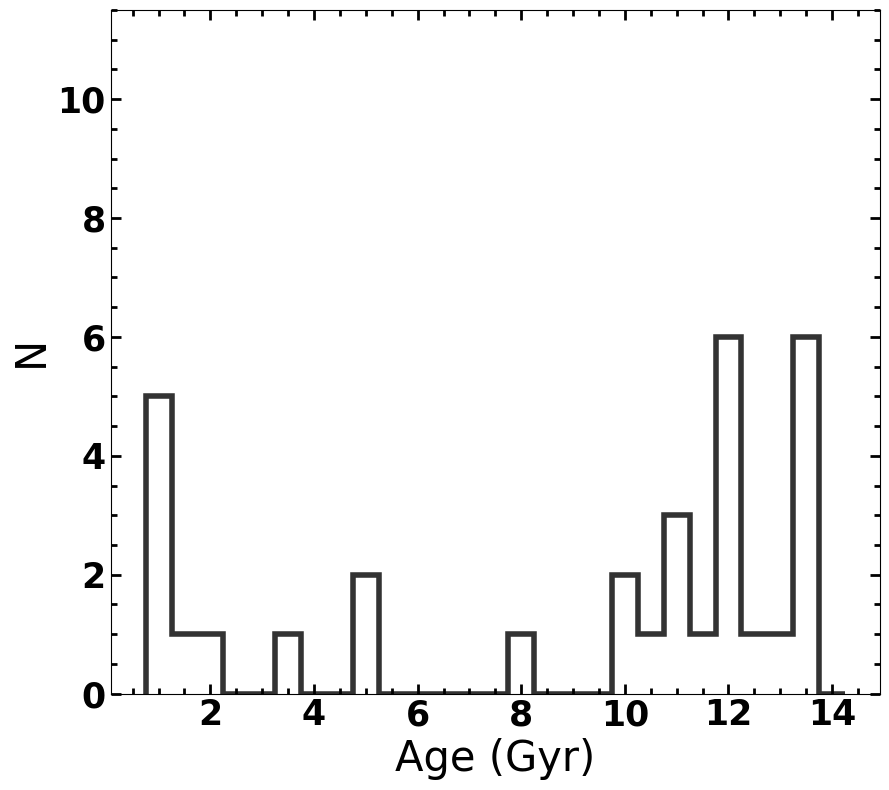}  
    \caption{Age distribution of GC candidates. The sample is dominated by old ages, as expected for GCs. The {\it black histogram} shows ages derived from spectral fitting. 
    }
    \label{fig:edad_distribucion}
\end{figure}

\begin{figure*} %
\includegraphics[width=\columnwidth]
{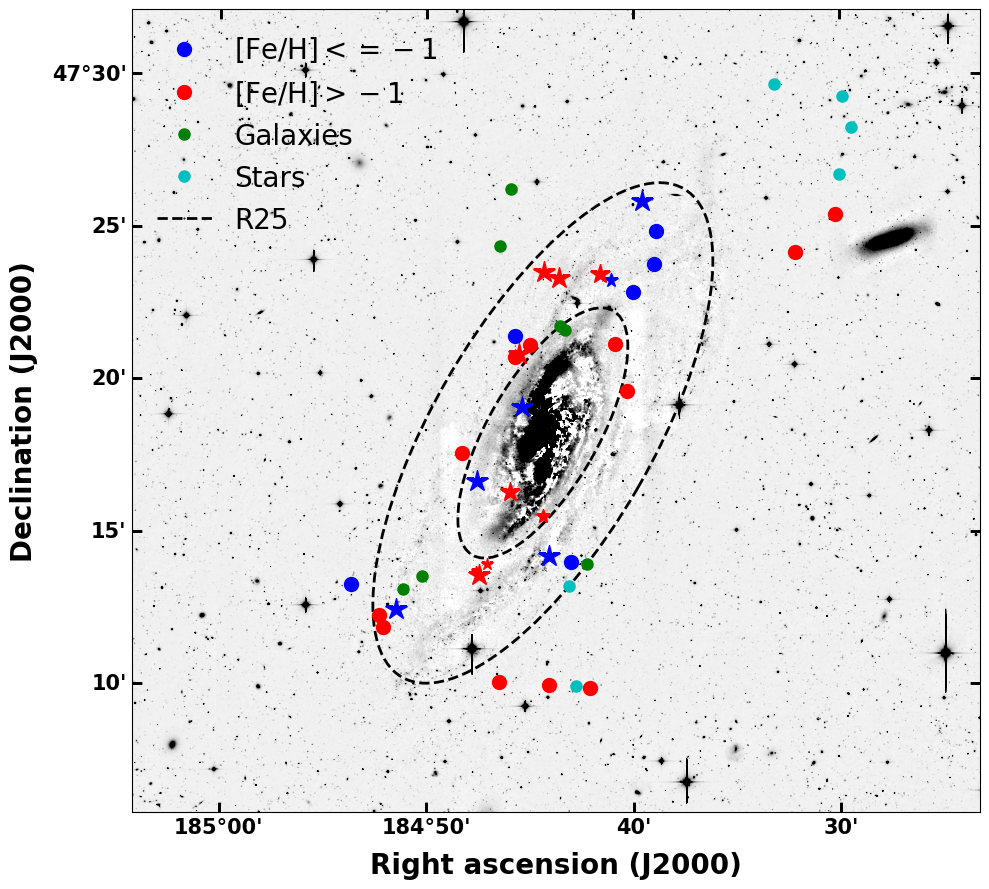}
\includegraphics[width=\columnwidth]
{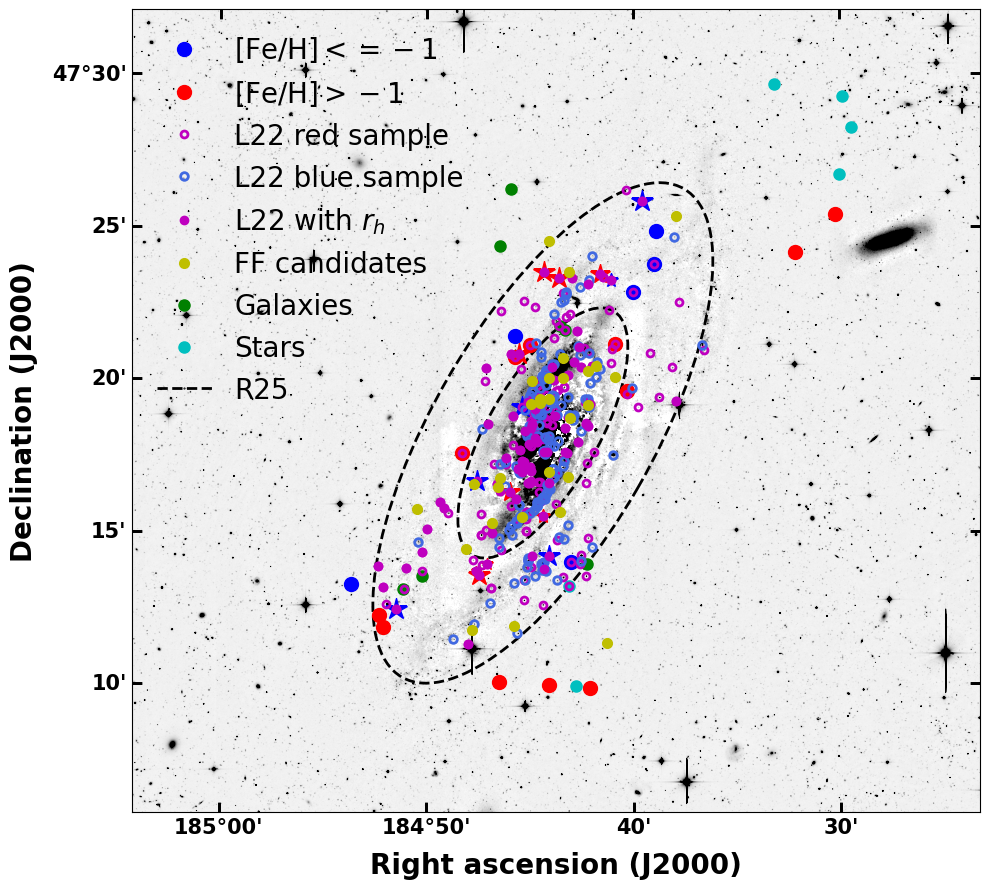}
    \caption{
    {\it Left panel:} spatial distribution of GCs with measured spectra overlaid on a CFHT $i$-band image.
    Metal-poor (\meta$\leq -1.0$) and metal-rich (\meta$ > -1.0$) GCs are shown in blue and red, respectively; background galaxies, foreground stars, and GCs with $r_{\mathrm{h}}$ measurements are shown in {\it green}, {\it cyan}, and {\it blue/red stars}.    
    {\it Right panel:} L22 classification. Old clusters are shown as solid (with $r_{\mathrm{h}}$) and open (without $r_{\mathrm{h}}$) {\it magenta dots}; young clusters are shown in {\it royal blue}; FF candidates in {\it yellow}.
    In both panels, north is up and east is to the left. Dashed ellipses indicate the 0.5 and 1 $R_{25}$ radii \citep{RC3}.
    }
    \label{fig:dist_espacial}
\end{figure*}

\subsection{Age distribution}
\label{sec:age}

The resulting age distribution for our spectroscopic GC sample is shown in the histogram in Fig~\ref{fig:edad_distribucion}. The distribution peaks at the oldest age bin, with 24 clusters older than 8 Gyr.
We consider these objects as genuine ``classical GCs'', similar in age to those found in the MW.
The remaining 10 clusters are significantly younger than typical Galactic GCs, with 7 of them younger than 3 Gyr. We refer to these objects as IACs, on account of their younger stellar populations.

The ages derived for our spectroscopic sample indicate that up to 31\% (10/32) of the GC candidates are not classical GCs comparable to those in the MW. In this work, we use the term “contamination” to refer to stellar clusters whose ages are inconsistent with a classical old GC population, including intermediate-age and relatively young clusters that enter GC candidate samples due to colour similarities. This effect is primarily driven by age–extinction degeneracy, whereby reddened, younger clusters may exhibit integrated colours similar to those of old, unreddened GCs in $(u-i)$-based colour 
spaces.
In G17, GC candidates were selected using the $(u^\ast - i')$ versus $(i' - K_s)$ colour–colour diagram, and a contamination fraction of $\sim$25\% was estimated by comparison with a control field (the Extended Groth Strip; \citealt{Davis:2007}), where no nearby GC systems are expected. Subsequent spectroscopic observations by G19 confirmed a contamination level of $\sim$30\%, primarily associated with foreground stars and background galaxies. In contrast, L22 employed an $(F336W - F435W)$ versus $(F435W - F814W)$ colour–colour diagram designed to mitigate the age–extinction degeneracy, and estimated a contamination fraction of $\sim$35\% attributed to relatively young ($\lesssim$3~Gyr) stellar clusters. These differences highlight that contamination fractions reported in the literature depend on both the adopted selection criteria and the specific definition of contaminants, which may range from non-cluster objects to non-classical globular clusters.

Accordingly, IACs are considered contaminants only when the scientific objective is to isolate a classical old GC system, such as that of the MW (L22). Alternative definitions exist in the literature, in which IACs are treated as bona fide members of a galaxy’s cluster population rather than contaminants. Consequently, inferred contamination fractions depend on the adopted scientific goals and selection criteria.
In the present work, we adopt a more robust strategy by combining full spectral fitting with age-sensitive spectral indices. 
This approach enables a clearer separation between classical old GCs and younger stellar systems within the spectroscopic sample. As a result, ten objects previously classified as GCs in G19 are re-identified as IACs (see columns 12 and 13 in Table~\ref{tabla:muestra}). These objects are not excluded from the analysis; however, their distinct age classification is explicitly accounted for when interpreting results that pertain specifically to the old GC population.

\begin{figure*} 
    \includegraphics[width=0.9\columnwidth]{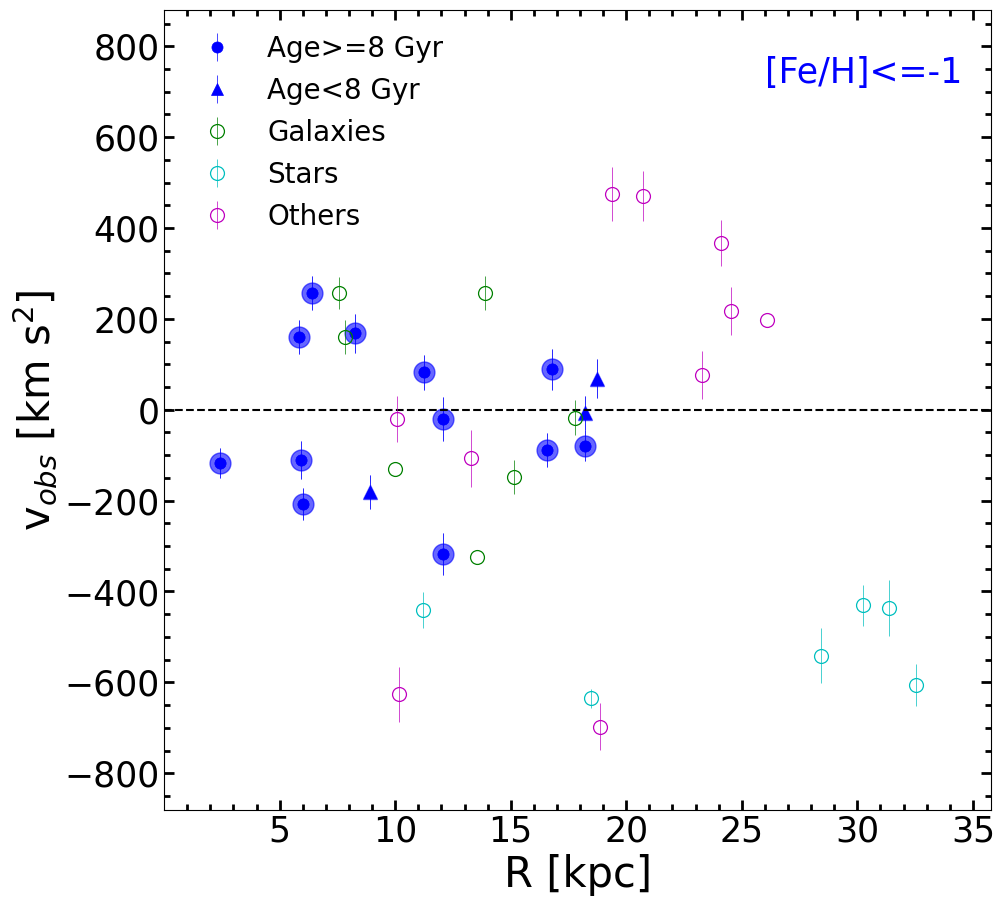}   
    \includegraphics[width=0.95\columnwidth]{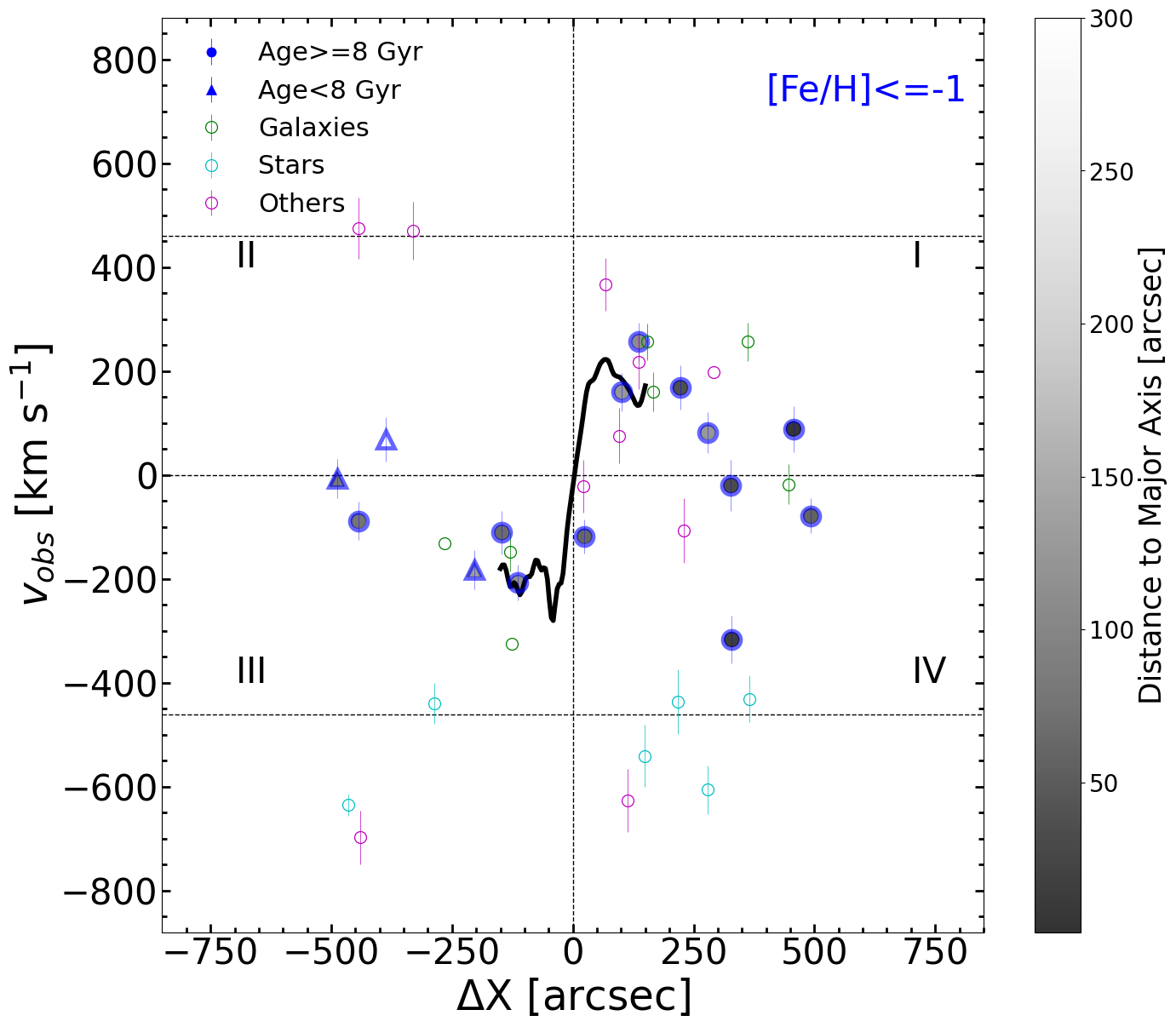}        
    \includegraphics[width=0.9\columnwidth]{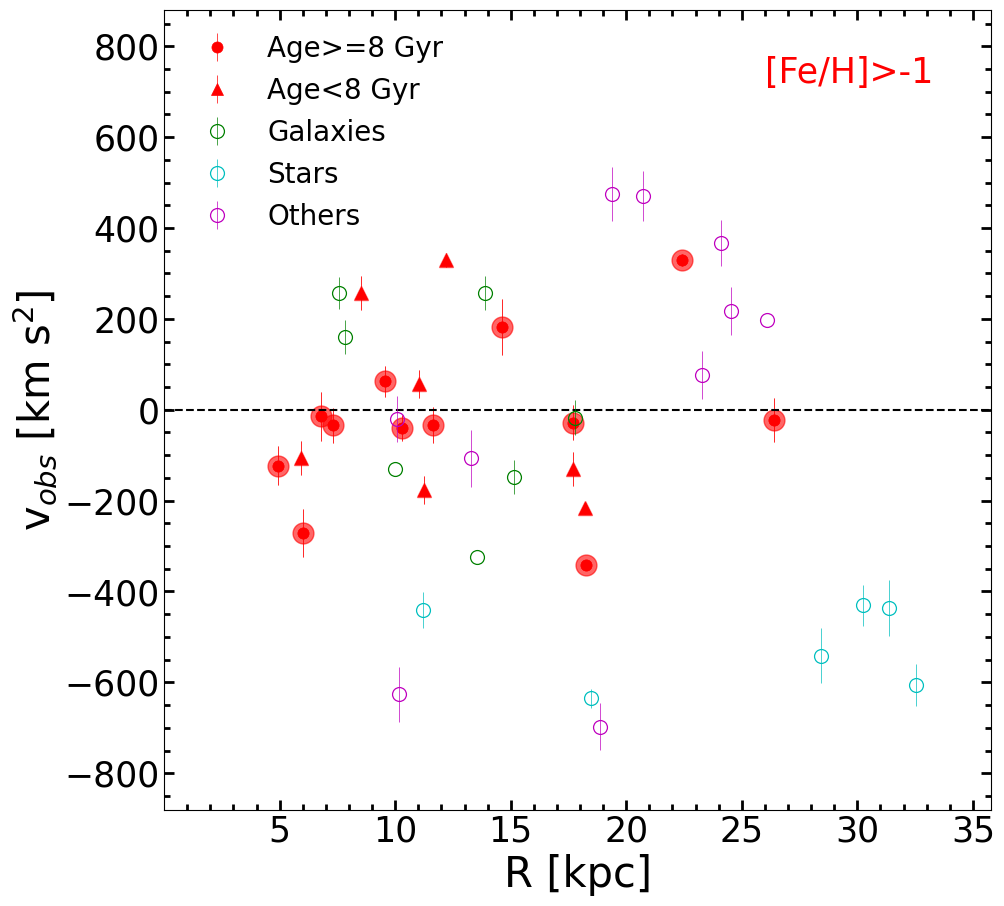}
    \includegraphics[width=0.95\columnwidth]{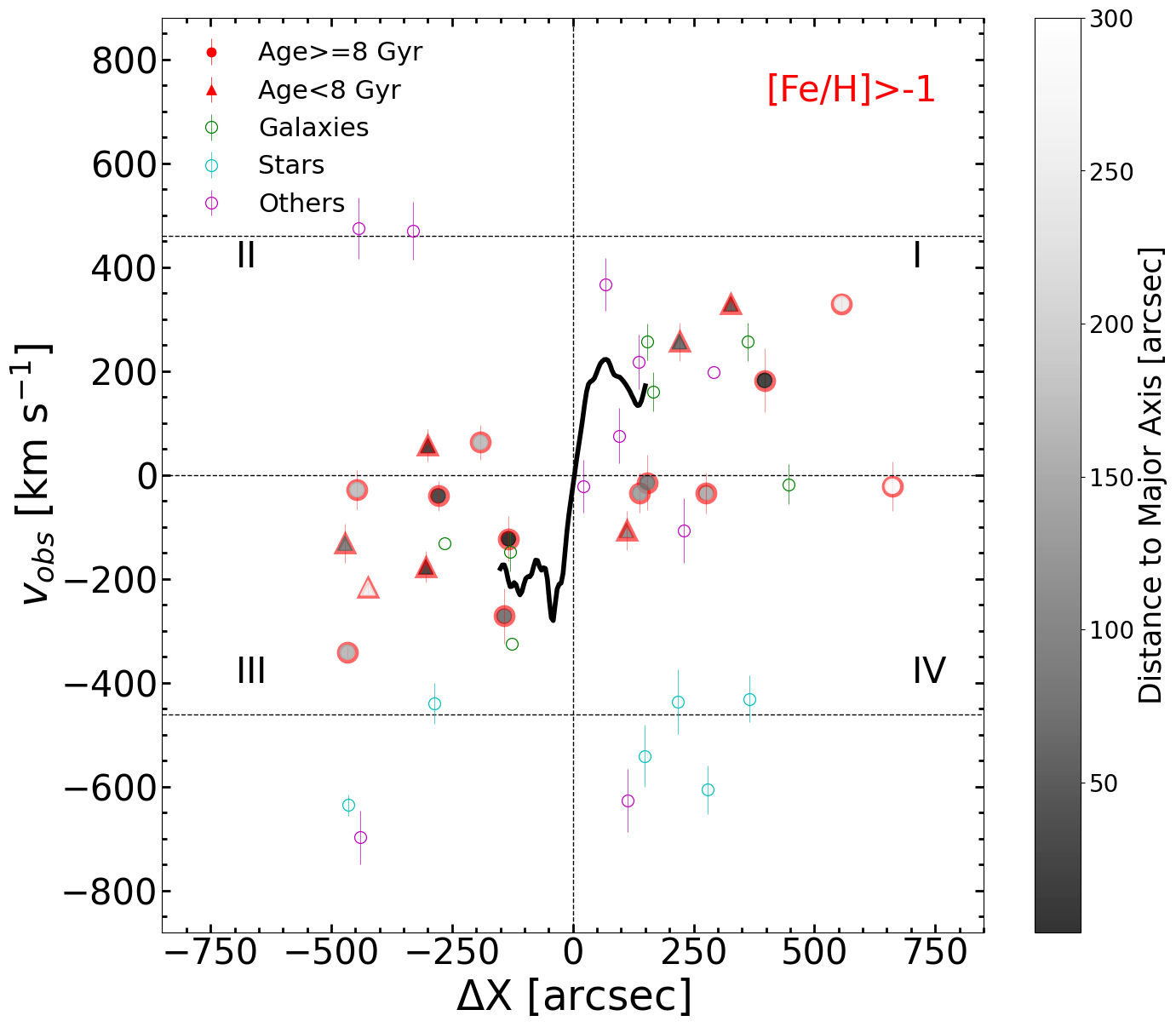}       
    \caption{GC phase-space diagrams. {\it Left panels:} $v_{\rm obs}$
    versus {\bf projected galactocentric distance.}
    {\it Right panels:} 
    velocity versus offset along the major axis of NGC 4258, with the galaxy centre marked by the vertical line. 
    The {\it solid black line} shows the intensity-weighted mean H I velocity from the HALOGAS data cube, and the {\it gray colour bar} indicates the projected distance of each GC along the axis.    
    {\it Top panels:} metal-poor clusters (\meta\ $\leq -1.0$) are shown as blue symbols; bottom panels: metal-rich clusters (\meta\ $> -1.0$) are shown in red. In all panels, {\it solid circles} correspond to clusters with ages $\geq$ 8 Gyr, while {\it solid triangles} indicate clusters with ages $<$ 8 Gyr. {\it Open green, cyan}, and {\it magenta circles} denote galaxies, stars, and other objects, respectively.} 
    \label{fig:velocities} 
\end{figure*}

G19 reported a mean age of $\sim$11~Gyr for their sample of GCs, derived from fitting the stacked spectra of the full sample. In our analysis, we find a mean age of $8.9 \pm 4.5$~Gyr, averaging over the ages derived from fits to the individual spectra of the full sample (including both IACs and GCs). However, when considering only the old GCs ($\mathrm{age} \geq 8$~Gyr), the mean age increases to $11.8 \pm 1.5$~Gyr, in good agreement with the results of G19. In contrast, the younger cluster population ($\mathrm{age} < 8$~Gyr) exhibits a mean age of $2.3 \pm 1.5$~Gyr.
The dominance of an old GC population with a mean age of $\sim$12~Gyr in NGC 4258 is consistent with an early formation epoch for the bulk of its GC system, in agreement with previous results from G19 and with observations of GC systems in other massive spiral galaxies, such as the MW and M31 \citep[][]{Schiavon:2005, Beasley:2005, Forbes:2010, Dotter:2010, Caldwell:2011}. The presence of a younger cluster population, with mean ages below 8~Gyr, may indicate later episodes of cluster formation or the accretion of younger stellar systems. Alternatively, these objects could represent massive IACs rather than classical GCs. The large age dispersion observed when considering the full sample likely reflects a combination of intrinsic age spread and uncertainties associated with age–metallicity degeneracy, highlighting the importance of separating the GC system into distinct age populations.

\subsection{Spatial and velocity distributions}
\label{sec:distribucion_velocidad}

In early-type galaxies, metal-poor GCs are typically found in the extended outer halo, while metal-rich GCs are more centrally concentrated \citep[e.g.,][]{Hargis:2014, Kartha:2014}. However, in late-type galaxies the situation is less clear, as detailed spatial and kinematic studies of their GC systems remain relatively scarce \citep[see also][]{Hargis:2014}. In general, metal-poor halo GCs and metal-rich disk or bulge GCs exhibit distinct kinematic behaviours: the former are primarily pressure-supported, while the latter tend to show significant rotation. Testing such trends requires GC samples with reliable velocity and metallicity measurements, ideally covering both the disk and halo regions. In the case of NGC~4258, our spectroscopic sample includes clusters located between 0.4 and 1~R$_{25}$, i.e., extending well beyond the innermost bulge and into the disk region (see left panel of Fig.~\ref{fig:dist_espacial}). Thus, while our data do not probe a fully spherical outer halo population, they do encompass the expected extent of the GC system in a spiral galaxy, similar to the distribution observed in the MW (Fig.~\ref{fig:mg_gcs}), where most clusters would appear projected on the disk if viewed face-on.
For simplicity, we refer to all spectroscopically confirmed clusters, whether classical GCs or IACs, as “GCs” throughout this section, unless otherwise stated.

\subsubsection{Spatial distribution}
\label{sec:espacial}

In the left panel of Fig.~\ref{fig:dist_espacial}, we show the spatial distribution of GCs from the spectroscopic sample, superimposed on the CFHT/MEGACAM $i$-band image. Metal-poor GCs are drawn with blue dots, and metal-rich ones with red dots. The outer ellipse in dashed lines indicates 1~$R_{25}$; its axes are $a = 18\farcm621$ and $b = 7\farcm243$ \citep{RC3}; the inner ellipse is scaled by a factor of 0.5, and marks 0.5~$R_{25}$. Most of the sample lies within 1~$R_{25}$, with only six GCs located outside this radius.

Two of these outermost GCs lie close to the companion galaxy NGC~4248 (distance modulus $m - M = 29.17$, $d$ = 6.8 Mpc; \citealt{Sabbi:2018}), whose central coordinates are RA $= 184\fdg457912$,\ Dec $= 47\fdg409153$; its 
heliocentric radial velocity
is $v = 482 \pm 10$ km s$^{-1}$ \citep{Spencer:2014}. For comparison, NGC~4258 has a systemic velocity of $461.0 \pm 0.3$ km s$^{-1}$ \citep{Pesce:2018}.
The similarity in systemic velocities and a projected separation of $\simeq$12.6~arcmin between the two galaxy centers (corresponding to $\simeq$28 kpc at a distance of 7.57 Mpc) suggest that the outermost GCs could be associated with either galaxy. To clarify their membership, we performed a simultaneous two-dimensional light decomposition of both galaxies using GALFIT \citep{Galfit:2002}. We then constructed a model of the main galaxy alone, adopting the same structural parameters derived from the two-galaxy fit. By dividing the main-galaxy model by the total model, we obtained a map quantifying the fractional contribution of the main galaxy to the total light distribution: pixels with values close to unity are dominated by the main galaxy, while values approaching $\sim$0.5 indicate regions where both galaxies contribute comparably. We find that the light of the main galaxy dominates well beyond the projected locations of the outermost GCs. Based on this photometric analysis, we therefore associate all GCs identified in this work with NGC~4258 \citep{Noordermeer:2008}.

The right panel of Fig.~\ref{fig:dist_espacial} shows, in addition to our spectroscopic sample, the old clusters (small magenta dots) and young clusters (small royal-blue dots) classified by L22. The ages of these clusters were determined based on their $(F435W - F814W)_0$ colours, according to the age-colour relation in SSP models: clusters with $(F435W - F814W)_0\leq 1.5$ were classified as young ({\it small royal-blue dots}), while those with $(F435W - F814W)_0 > 1.5$ were classified as old ({\it small magenta dots}).
Additionally, we highlight a population of more extended clusters, the faint fuzzies clusters candidates, (i.e., with larger $r_h$, {\it small yellow dots}), reclassified in this study based on their sizes (see Section~\ref{sec:size_distribution}). Beyond 0.5~$R_{25}$,a population of GC candidates ({\it magenta dots}) is apparent; 
however, these require spectroscopic confirmation and, therefore, new observations are necessary.

\begin{figure}
    \includegraphics[width=0.9\columnwidth]{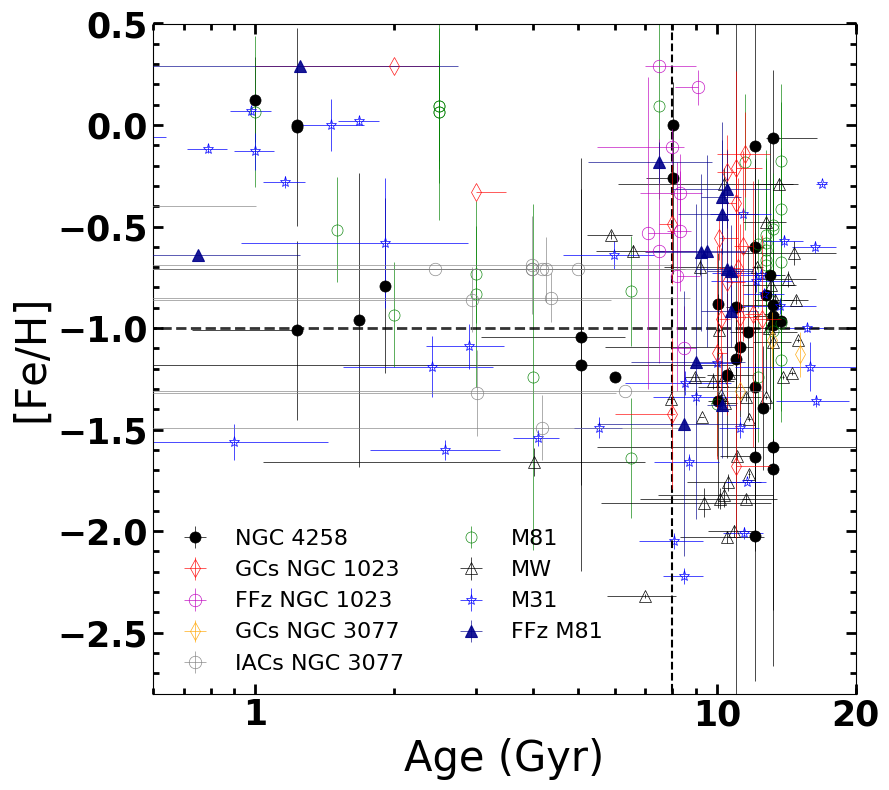}\\
    \includegraphics[width=0.9\columnwidth]{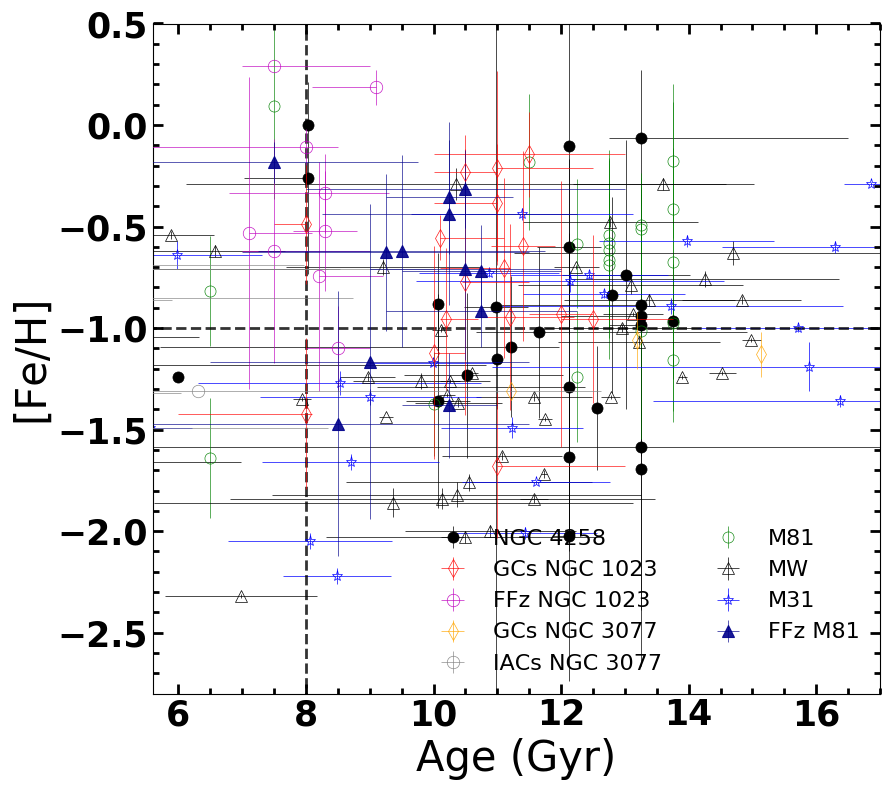}
    \caption{Metallicity versus age for GCs in different galaxies. NGC 4258 ({\it black circles}); M81 ({\it open green circles}); the MW ({\it open black triangles}); M31 ({\it open blue stars}); 
    NGC 1023 ({\it open red diamonds}); NGC 3077 ({\it open gold diamonds}).
    Faint fuzzies in NGC 1023 and NGC 3077 are shown as {\it open magenta} and {\it grey circles}, respectively. 
    In both panels, the {\it dashed horizontal line} marks the division between metal-rich ([Fe/H] $> -1.0$) and metal-poor ([Fe/H] $\leq -1.0$) clusters, while the {\it dashed vertical line} separates intermediate-age and old clusters. Top panel: logarithmic age scale; bottom panel: linear age scale.
    }
    \label{fig:metalicidad_edad}
\end{figure}

\subsubsection{Kinematics}
\label{sec:velocidad}
In Fig. \ref{fig:velocities}, left panels, we show the 1D phase-space diagram, in the rest frame, for the sample of GCs, assuming that the galaxy systemic velocity is 461$\pm$0.3~km~s$^{-1}$ \citep{Pesce:2018}. Metal-poor and metal-rich GCs are shown in blue and red colours, respectively. 
The sample is also divided by their ages: solid circles and triangles indicate, respectively, GCs older and younger than 8~Gyr. 
Additionally, for comparison, the velocities of contaminants, such as galaxies (empty green circles), stars (empty cyan circles) and other objects (empty magenta circles), are also shown.
In such diagram, the object location is related to the kinematics of the component it belongs to (i.e., disk or bulge/halo) and to the time since its first infall into the galaxy halo \citep{Rocha:2012}. In fact, the outer envelope in the  $V_{\rm obs}$ {\it versus} $R$ space is generally dominated by recently accreted objects, while objects with velocities closer to the galaxy systemic velocity and smaller galactocentric distances have been accreted further back in time  \citep{Rocha:2012}.
In the left panels of Fig. \ref{fig:velocities},   
both metal-poor and metal-rich clusters are found between 1 and 5 kpc, and there exists a concentration of metal-rich ones between 6-10~kpc.
There are scarce clusters between 12 and 17 kpc, and again both types of clusters are found between 18 and 20 kpc.
The two metal-rich objects farther away than 20~kpc are close to NGC~4248.

The right panels of Fig. \ref{fig:velocities} shows the velocity versus distance along the major axis. We used the neutral hydrogen (H$_{\textsc{I}}$) data cube of NGC 4258 obtained with the Westerbork Synthesis Radio Telescope as part of the Hydrogen Accretion in LOcal GAlaxieS (HALOGAS) survey \citep{Heald:2011} to extract a linear spectral cut across the galaxy, aligned with the position angle of the major axis \citep[150°;][]{RC3} and going through the central coordinates (\textsc{ra}=184$\fdg$739602, \textsc{dec}=47$\fdg$303973). The cut has a total angular width of 5~arcmin, extending 2.5~arcmin on each side of the center. The coordinate along this line, i.e. the distance from the center of the slit, is expressed in arcsec, with 0~arcsec at the galaxy center and negative and positive values tracing the two opposite directions along the major axis. At each distance, we computed the intensity–weighted mean velocity of the neutral hydrogen emission, producing a one-dimensional velocity profile (in km~s$^{-1}$) that characterizes the kinematics of the inner 5~arcmin of the system, shown as the {\it solid black line} in right panels of Fig~\ref{fig:velocities}.
The {\it gray color bar} indicates the projected distance to the major axis for each GC. Most of the clusters located in quadrants I and III follow the HI rotation curve, especially the ones with more intense gray colours (closer to zero in the colour bar); these are likely associated with the disk. We note that we only measure the component of the velocity projected along the line of sight; therefore, for clusters further away from the major axis, this velocity will be lower than the HI rotation, but they could still 
follow the disk's kinematics. Objects in quadrants II and IV
are probably associated with the halo, having velocities 
quite different from those of the HI disk.

\subsection{Cosmological implications from metallicity versus age diagram for spiral and lenticular galaxies (II)}
\label{sec:age_metalicidad}

Figure \ref{fig:metalicidad_edad} shows the metallicity-age diagram for the GCs-NGC~4258 sample, together with spectroscopic results for other galaxies from the literature. The top panel shows the ages on a logarithmic scale, whereas the bottom panel zooms-in for ages $\geq$8~Gyr with a linear scale, to show metallicity-age trends for classical GCs. A dashed horizontal line divides metal-poor (\meta$\leq-$1.0) from metal-rich (\meta$>-$1.0) GCs. The sources from the literature are as follows: MW (empty black triangles) and M31 (empty blue stars), \citet{Cezario:2013}; these authors used the ULySS package \citep{Koleva:2009} to derive the metallicities and ages. 
Also considered are NGC~1023 GCs (empty red diamonds) and FFs (empty magenta circles) from \citet{Miguel:2025}, and NGC~3077 GCs (empty gold diamonds) and IACs (empty gray circles) from \citet{Ovando:2024}.

In the case of NGC~4258, 45\% of the objects in the old sample ($>$8~Gyr) are metal-poor.
Hence, although projected on the disk of NGC 4258, they seem to genuinely belong to the galaxy halo. 
On the other hand, 85\% of the young ($<$3~Gyr) GCs of NGC~4258 are  metal-rich.
The distribution of the  younger GCs in NGC~4258 is consistent with that observed for the younger sample of M31 (empty blue stars). 
Intermediate-age clusters that have photometric and morphological characteristics similar to the classical GCs are observed in NGC~4258.

Metal-rich objects dominate the sample at ages $<$ 3 Gyr, while metal-poor GCs are scarce at ages younger than 8 Gyr (only three objects are identified as such in NGC~4258). This suggests that, if metal-poor GCs in the inner disk formed {\it in situ}, during the accretion of gas-rich dwarf galaxies, 
such process must have ceased abruptly, at the latest around $\sim$ 6 Gyr after the Big Bang ($z\sim$ 1). This implies that, by that epoch, most of the accreted galaxies had already enriched their interstellar medium to higher metallicities. While the accretion of satellite galaxies and the formation of GC-like clusters likely continued beyond this point, the newly formed clusters were predominantly metal-rich.

Within the full sample shown in Fig.~\ref{fig:metalicidad_edad}, extragalactic GCs with spectroscopic age estimates are predominantly metal-rich, while most of the metal-poor GCs belong to the Milky Way's subsample. Specifically, of 41 MW GCs, 19 are older than 8~Gyr and have $\mathrm{[Fe/H]} \leq -1.0$.
This trend may partially arise from observational biases, as spectroscopic studies often prioritize regions with high object densities to maximize the number of targets per pointing. This generally favours environments as close to the center as the background allows, given the customary radial distribution of GC systems. However, in the case of NGC~4258, there are both metal-poor and metal-rich objects among the relatively few old GCs, suggesting that selection effects alone cannot fully account for the observed distribution.
Alternatively, the observed age distribution of the GC system in NGC~4258 may reflect intrinsic properties of the galaxy, potentially linked to its formation and accretion history, or to the presence of a population of intermediate-age clusters that contaminate the classical GC sample.
On the other hand, among the clusters younger than 3 Gyr, there are five metal-poor cases, all in M31.
Given the very small numbers involved and the typical uncertainties in spectroscopic age and metallicity determinations, these cases should be regarded as tentative. If confirmed, such young, metal-poor clusters would be difficult to reconcile with standard models of star cluster formation, which predict that recently formed clusters should originate from chemically enriched gas and thus display higher metallicities \citep{Kruijssen:2014}. Possible explanations include atypical formation environments (e.g., accretion of low-metallicity gas; \citealt{Fensch:2019}), residual age–metallicity degeneracy effects, or even misclassifications.    
At any rate, the nature of these objects remains uncertain and should be confirmed by future observations.

In the hierarchical galaxy formation scenario \citep[e.g.,][]{Cote:1998, Strader:2005, Forbes:2018}, metal-poor GCs are formed in the halos of low-mass galaxies, which are later accreted by more massive systems through merger events. Within this framework, metal-poor GCs are expected to be among the oldest stellar systems \citep[e.g.,][]{Peng:2004, Beasley:2008}. However, this expectation contrasts with the trend shown in Fig.~\ref{fig:metalicidad_edad}, where some metal-poor GCs appear younger ($2<$ Age $<8$~Gyr).  
This discrepancy is difficult to reconcile unless the spectroscopic age estimates are affected by an unrecognized age–metallicity degeneracy. Conversely, the existence of old (12–13 Gyr) metal-rich GCs can be reasonably explained within a cosmological context, as metal enrichment in GCs can occur on timescales shorter than 1 Gyr. 

The non-linear colour--metallicity relations observed in GC systems imply that photometric colour bimodality does not necessarily correspond to a true metallicity bimodality \citep[e.g.,][]{Yoon:2006, Blakeslee:2012}. In this context, our spectroscopic metallicities provide a more direct diagnostic of chemical enrichment. The metallicity distribution of GCs in NGC 4258 appears to be dominated by a single peak at 
[Fe/H]$=-$1.0, with no clear evidence for the classical bimodality commonly observed in massive galaxies. 
The derived metallicity indicates that the system is predominantly metal-poor, rather than metal-rich. This suggests that the GC system of NGC 4258 is dominated by an old, metal-poor population, while a distinct metal-rich (red) subpopulation, if present, is either weak or not clearly resolved in the current data. Alternatively, observational biases such as incompleteness against faint, metal-poor clusters and colour-metallicity degeneracies may affect the apparent shape of the distribution. In addition, NGC~4258 is an intermediate-mass spiral galaxy ($M_\star \sim 2\times10^{10}\,M_\odot$ \citealt{Lomeli:2022b}), whose GC system is considerably less populous than those of massive elliptical galaxies (e.g., $M_\star \gtrsim 1\times10^{11}\,M_\odot$ \citealt[][]{Peng:2006}), where metallicity bimodality is most clearly observed. Overall, the observed distribution contrasts with the pronounced bimodality commonly found in rich GC systems associated with massive early-type galaxies.

Recent cosmological simulations have further refined our understanding of GC metallicity distributions. Results from the E-MOSAICS project \citep{Pfeffer:2023} show that, in massive galaxies ($M_\ast > 10^{10}$~\mso), an initially unimodal GC metallicity distribution can evolve into an apparently bimodal one through the preferential disruption of clusters, without requiring distinct formation channels or major accretion events. In this context, the unimodal metallicity distribution observed in NGC~4258 may indicate that its GC system has not experienced sufficient dynamical processing to develop a bimodal structure. This is consistent with the relatively moderate mass of the galaxy and suggests that the observed metallicity range may largely reflect the initial conditions of GC formation, with limited evidence for significant subsequent dynamical processing.

\section{Conclusions}

We present a spectroscopic study GC candidates in the nearby spiral galaxy NGC~4258, based on new multi-object observations obtained with GTC–OSIRIS. Reliable age and metallicity estimates were derived for 34 objects with continuum signal-to-noise ratios greater than 10. Using a combination of age-sensitive spectral indices and SSP model fitting, we confirm 24 objects as classical old GCs with ages $\gtrsim 8$~Gyr, while the remaining ten ($\sim$30\%) are identified as intermediate-age clusters.

By combining the age and metallicity measurements for NGC~4258 with comparable spectroscopic data for GC systems in other nearby spiral galaxies, we investigate global trends in the age–metallicity plane. We find that metal-rich ([Fe/H] $>-1$) clusters in spirals are predominantly either very old ($\gtrsim 12$~Gyr) or relatively young ($<8$~Gyr), whereas the intermediate-age regime (8–12~Gyr) is largely populated by metal-poor clusters. Although the limited sample sizes and projection effects in non edge-on spirals hinder firm constraints on the fraction of old, metal-poor GCs, the absence of young metal-poor clusters suggests that significant accretion of metal-poor gas capable of forming new GCs has not occurred in recent cosmic times. Metal-poor clusters accreted at late times are therefore likely to have formed at early epochs in their progenitor systems.

These results highlight the importance of extending future spectroscopic surveys to the outer halos of spiral galaxies, where old, metal-poor GCs are expected to be more abundant and less affected by projection effects. Finally, as a complementary outcome, a reanalysis of the photometric sample of L22 led to the reclassification of approximately 30 objects as FF cluster candidates.

Overall, our results support a scenario in which GC formation in spiral galaxies proceeds over extended timescales, with metal-poor clusters tracing early assembly processes and younger populations reflecting more recent, metal-enriched star formation. Future spectroscopic surveys in this and other galaxies will be essential to place tighter constraints on these processes.

\section*{Acknowledgements}

LLN thanks Conselho Nacional de Desenvolvimento Científico e Tecnológico (CNPq) for granting the postdoctoral research fellowship 151798/2025-7.\\
R.A.G.L. acknowledges the financial support of DGAPA, UNAM, project IN106124, as well as program PASPA; also, profuse thanks to Riccardo Scarpa, who tracked down the weather information for the 2018 observing run.\\
VF acknowledges support from the Funda\c{c}\~ao de Amparo \`a Pesquisa do Estado do Rio de Janeiro (FAPERJ) through the NOTA 10 postdoctoral program (E-26/200.181/2025, E-26/200.182/2025). \\  
AC acknowledges the grant 316868/2023-0863 of CNPq.\\
This research made use of data from WSRT HALOGAS-DR1. The Westerbork Synthesis Radio Telescope is operated by ASTRON (Netherlands Institute for Radio Astronomy) with support from the Netherlands Foundation for Scientific Research NWO. \\

Facility: GTC, CFHT, HST, WSRT, GAIA.

Software: GALAXEV \citep{Bruzual:2003}, GMM \citep{Muratov:2010}, GTCMOS \citep{Mauricio:2016}. {\sc IspecFit} \citep{Lomeli:2024}, the software is currently private; researchers interested in using it should contact the authors.
Currently available upon request from the corresponding author.

\section*{Data Availability}

The paper is based on publicly available archival data. The processed fits files and data tables will be shared on reasonable request to the first author.



\bibliographystyle{mnras}
\bibliography{example} 




\appendix

\section{Spectral Analysis of the Possible Effects of BHB Stars}

\begin{figure*}
    \centering
    \includegraphics[width=0.80\linewidth]{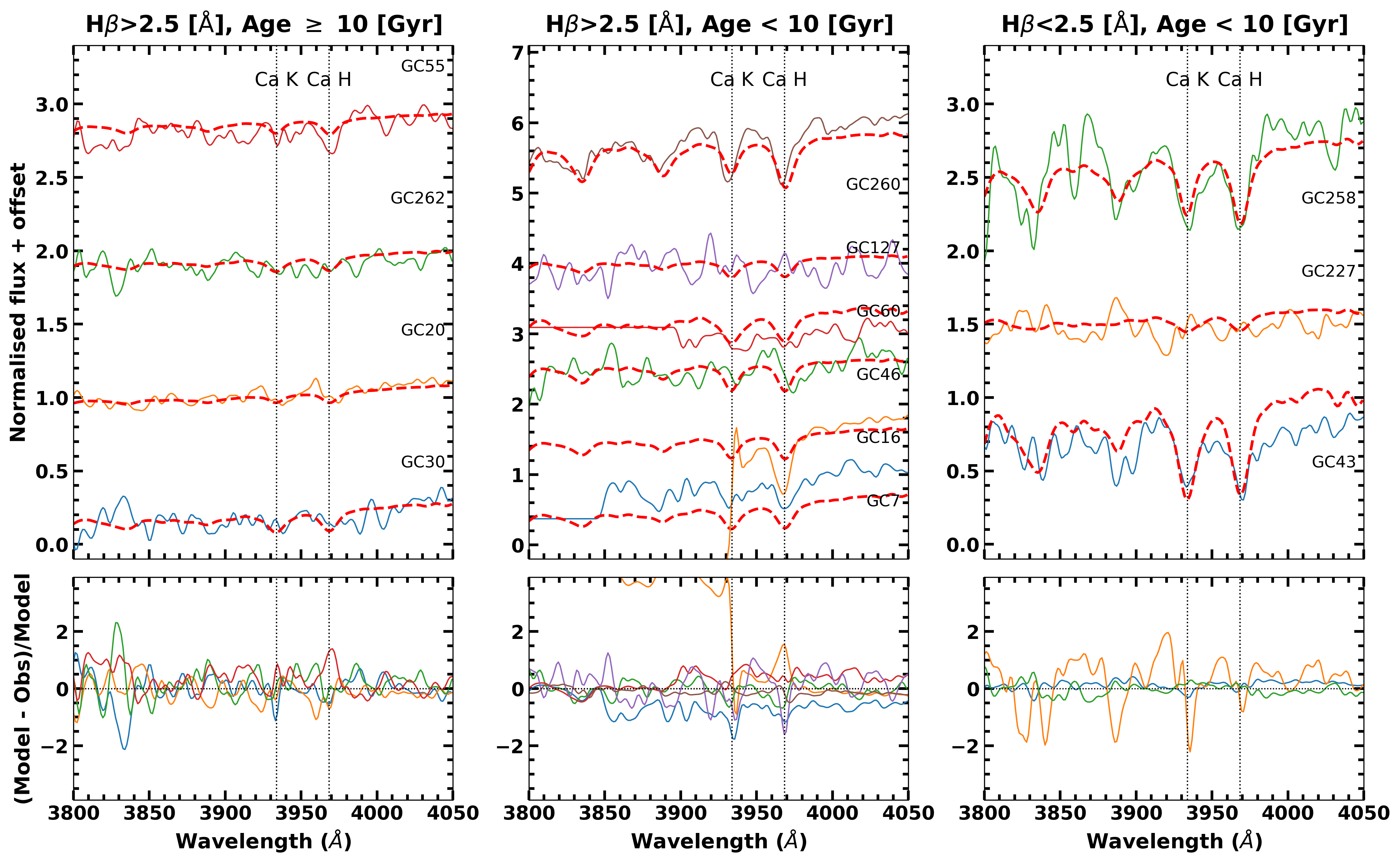}\\
    
    \includegraphics[width=0.80\linewidth]{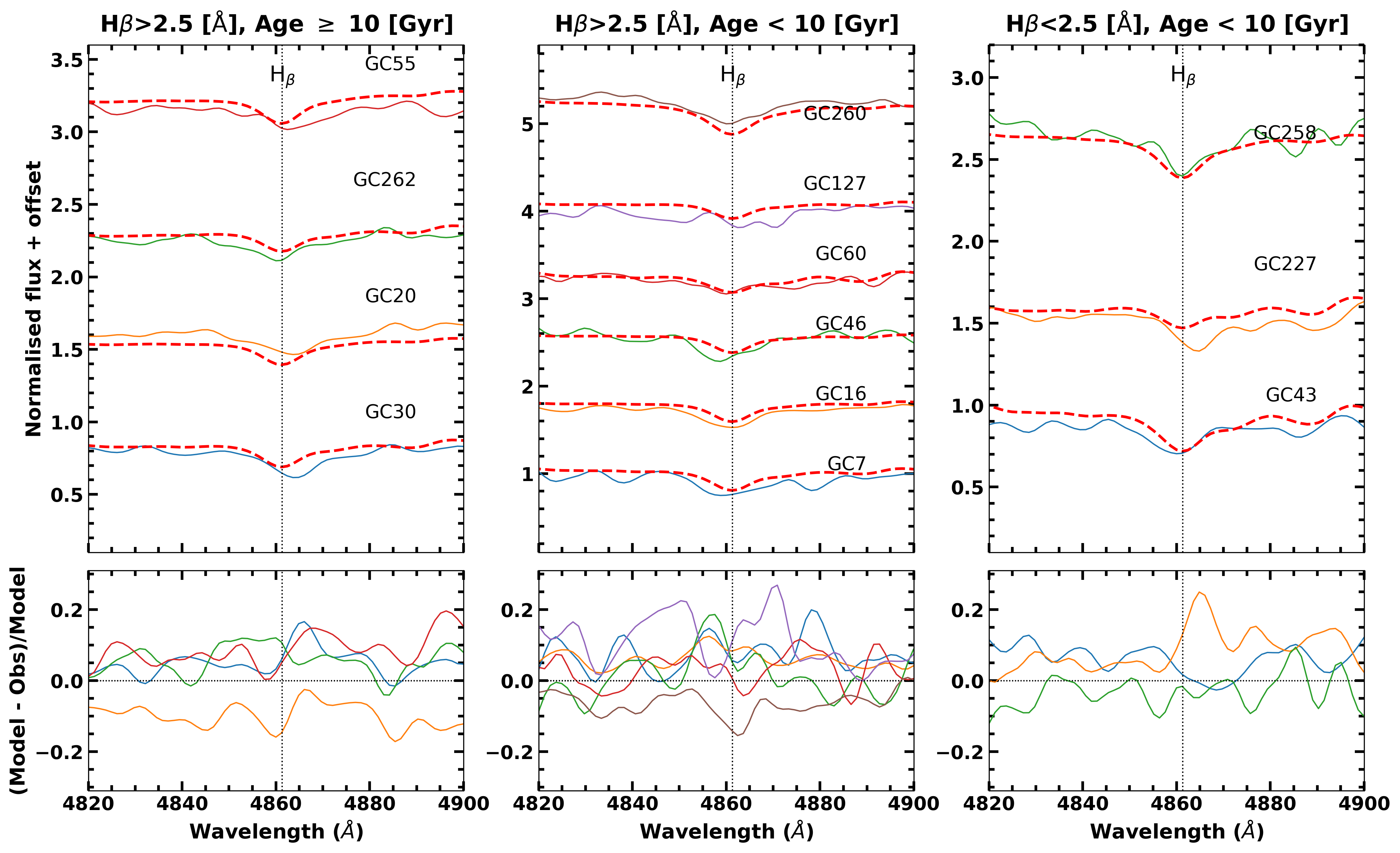} 

    \caption{Ca H+K (top) and H$\beta$ (bottom) spectral comparison.
    The red dashed lines represent the models, while the colored solid lines represent the observed spectra. The inset panels show the residuals for the corresponding spectra.
    {\it Left panels:} GCs with H$\beta$ > 2.5~\AA\ and Age $\geq$ 10~Gyr.
    {\it Central panels:} GCs with H$\beta$ > 2.5~\AA\ and Age $<$ 10~Gyr.
    {\it Right panels:} GCs with H$\beta$ < 2.5~\AA\ and Age $<$ 10~Gyr.
    }
    \label{fig:spectra_ca}
\end{figure*}

Figure~\ref{fig:spectra_ca} shows a comparison of the GC spectra with their corresponding best-fitting models around the Ca H+K region (top panels) and the H$\beta$ line (bottom panels). Following the analysis of \citet[][]{Cabrera:2022} and the discussion in  Section~\ref{seccion:blue_stars}, we examined the residuals for patterns that could indicate the presence of BHB stars. We do not find such patterns in any of the GCs, suggesting that the observed spectra are not noticeably affected by the presence of BHB stars.

\section{Spatial Distribution of the MW GC System}

\begin{figure*}
    \centering
    \includegraphics[width=0.8\linewidth]{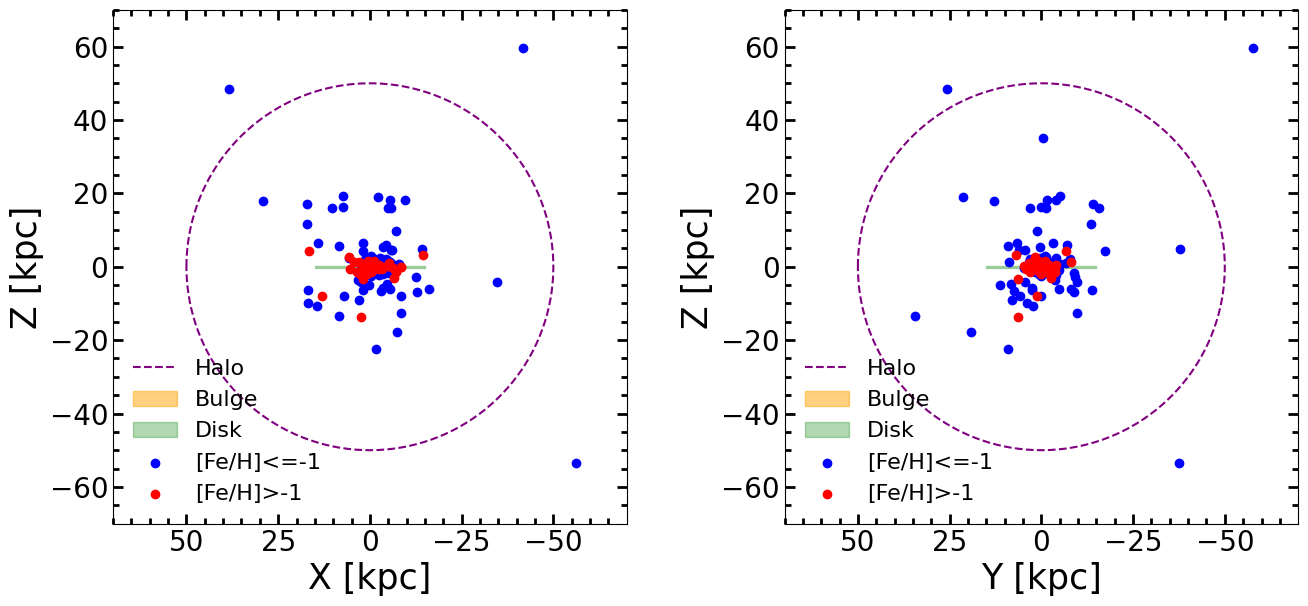}
    \includegraphics[width=0.8\linewidth]{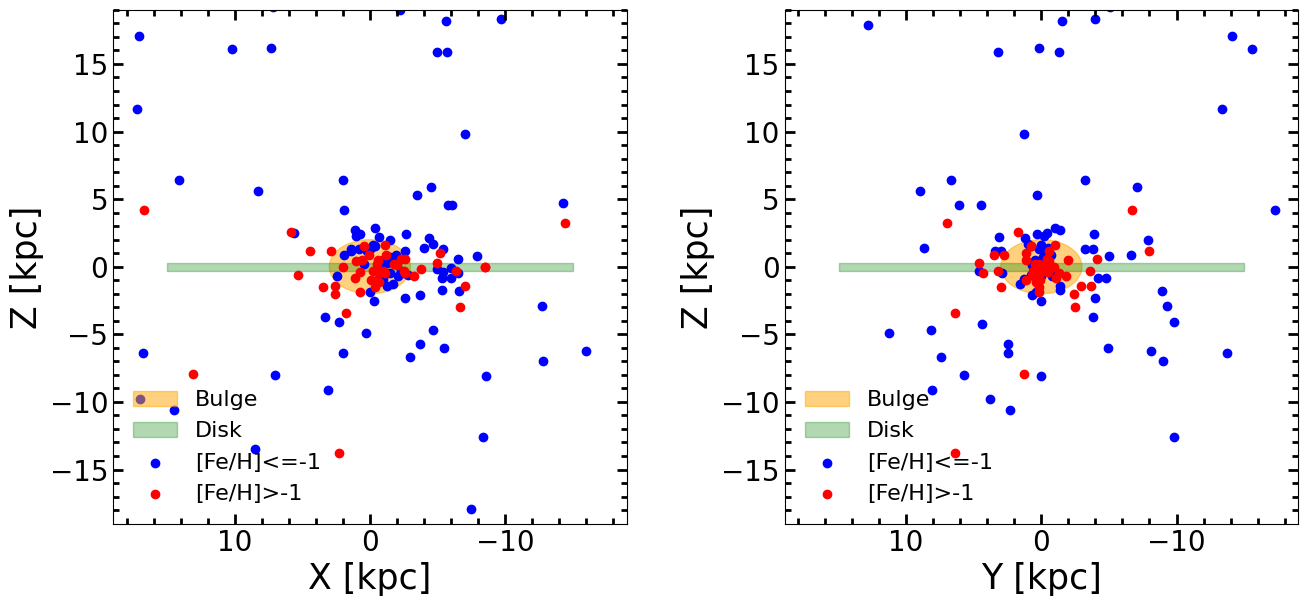}
    \caption{Spatial distribution of Milky Way globular clusters (MW-GCs) from the \citet{Harris:1996, Harris:2010}
    catalog, separated into metal-poor ({\it blue circles}) and metal-rich ({\it red circles}) subpopulations.
    \textit{Top panel:} all clusters out to $\sim 60$ kpc, highlighting the extent of the halo GC distribution ({\it magenta dashed line}).
    \textit{Bottom panel:} zoom into the inner $\sim 20$~kpc, showing the concentration of clusters associated with the bulge ({\it large yellow circle}) and disk ({\it large green square}) components of the MW.
    }
    \label{fig:mg_gcs}
\end{figure*}

The spatial distribution of the GC system in the Milky Way (MW) is shown in Figure~\ref{fig:mg_gcs}, based on the catalogue of \citet[][]{Harris:1996}, updated by \citet[][]{Harris:2010}. This distribution provides a reference for comparison with the GC system of our target galaxy. For a spiral galaxy similar to the MW, GCs belonging to both the halo and the disc can be projected onto the disc region when the galaxy is viewed face-on.

\bsp	
\label{lastpage}
\end{document}